\documentclass[aps,10pt,onecolumn,pre,superscriptaddress,longbibliography,notitlepage]{revtex4-1}
\usepackage{graphicx,amsmath,amssymb,mathrsfs,dsfont}
\usepackage[colorlinks=true, citecolor=blue, urlcolor=blue, linkcolor=red]{hyperref}
\begin{document}
\title{Quantum Adiabatic Perturbation Theory for Open Quantum Systems}
\author{Jun-Hao Fang}
\affiliation{Key Laboratory of Quantum Theory and Applications of Ministry of Education, Lanzhou Center for Theoretical Physics and Key Laboratory of Theoretical Physics of Gansu Province,
Lanzhou University, Lanzhou 730000, China}
\author{Hong-Gang Luo}
\affiliation{Institute of Fundamental Physics and Quantum Technology, Ningbo University, Ningbo 315211 China}
\affiliation{Key Laboratory of Quantum Theory and Applications of Ministry of Education, Lanzhou Center for Theoretical Physics and Key Laboratory of Theoretical Physics of Gansu Province,
Lanzhou University, Lanzhou 730000, China}
\author{Wei Wu}
\email{wuw@lzu.edu.cn}
\affiliation{Key Laboratory of Quantum Theory and Applications of Ministry of Education, Lanzhou Center for Theoretical Physics and Key Laboratory of Theoretical Physics of Gansu Province,
Lanzhou University, Lanzhou 730000, China}

\begin{abstract}
The adiabatic approximation is widely applied to investigate the dynamics of closed quantum systems, providing an analytical solution that clarifies how slowly quantum systems evolve and how geometric phases accumulate. The concept of adiabatic approximation has been generalized to open quantum systems governed by Liouvillian superoperators, in which this approximation is formulated by neglecting the transitions between instantaneous generalized eigenspaces associated with distinct Liouvillian eigenvalues. However, this traditional picture is essentially an oversimplified description, typically requiring the total evolution time to be sufficiently long, and it leaves the finite-time nonadiabatic corrections largely unexplored. To address this problem, we establish a systematic quantum adiabatic perturbation theory (QAPT) to derive the solutions of convolutionless master equations as power series in the inverse evolution time. The zeroth-order term reproduces the traditional adiabatic approximation, while the nonadiabatic effects are incorporated order by order through a solvable recursion relation with self-consistent initial-state conditions. Applied to finite-time thermodynamic processes, our proposed QAPT reveals a novel phenomenon of directional-anomaly-induced chiral quantum work, which is missed under the adiabatic approximation. Deepening our understanding of nonadiabatic dynamics of open quantum systems, our result lays the foundation for designing and optimizing finite-time quantum heat engines.
\end{abstract}

\maketitle

\section{Introduction}\label{sec:1}

Quantum dissipative dynamics, which describes the decoherence or relaxation dynamics induced by the interaction between a quantum system and its surrounding environment, plays a very important role in many research fields, such as quantum information science and technology~\cite{PhysRevLett.112.120405,PhysRevLett.127.060501,PhysRevLett.109.233601,PhysRevLett.128.180602,ltfw-4fwn}, condensed matter and materials~\cite{PhysRevLett.75.501,PhysRevLett.80.1038,PhysRevB.85.140506,RevModPhys.94.045006,Blach2025}, as well as chemical and biological physics~\cite{Cleary_2013,doi:10.1073/pnas.2220477120,10.1063/5.0336707,10.1021/acs.jpcb.6c00303,Lee2024}. The time-convolutionless quantum master equation, involving a time-local Liouvillian, is a widely used tool for describing the evolution of open quantum systems~\cite{BREUER200136,PhysRevB.83.115416,PhysRevA.97.022114,Tokuyama1976,Shibata1977}. The famous Gorini-Kossakowski-Sudarshan-Lindblad master equation~\cite{10.1063/1.522979,Lindblad1976} is one of the most common and widely recognized time-convolutionless master equations. Its Liouvillian consists of a unitary part generated by the system's Hamiltonian and a non-unitary part formed by the dissipation operators, either of which can be time-dependent. In this sense, the time dependence of the Liouvillian may originate from time-dependent external fields controlling the Hamiltonian of the system~\cite{PhysRevA.81.022117,PhysRevE.91.030101,RevModPhys.97.025004}, or from time-dependent dissipation operators, as is often encountered in many non-Markovian dynamics~\cite{PhysRevLett.103.210401,PhysRevLett.112.120404,PhysRevA.89.042120,RevModPhys.88.021002}. Such a time dependence makes the master equation difficult to solve. Analytical solutions can be obtained only in very few examples~\cite{10.1063/1.3078024,Xu_2009,PhysRevE.84.051112}. To address this challenge, one either seeks numerical solutions~\cite{10.1063/5.0011599,PhysRevE.100.053305,PhysRevResearch.5.013181,Reyes-Osorio_2026} or resorts to certain approximative treatments~\cite{BREUER200136,PhysRevB.83.115416,Avron2013}. Compared with purely numerical simulations, an approximate but analytical result can provide more physical information and build a clearer physical picture.

Among various approximations, the adiabatic approximation provides a simple but practical way to investigate the time-convolutionless quantum master equation. This approximation, originally developed for closed quantum systems slowly driven by a time-dependent Hamiltonian~\cite{BornFock1928,PhysRevA.1.419,PhysRevLett.51.2167,PhysRevA.72.012114,PhysRevLett.101.060403}, has been generalized to the case of open quantum systems~\cite{PhysRevA.71.012331,PhysRevA.72.022328,Yi_2007,PhysRevLett.105.050503}. As demonstrated in Refs.~\cite{PhysRevA.71.012331,PhysRevA.102.052215}, under appropriate adiabatic conditions, the time-dependent Liouvillian superoperator decomposes into some dynamically-decoupled Jordan blocks, which remain preserved under the adiabatic dynamics. By neglecting the transitions between different Jordan blocks, one can analytically obtain an adiabatic approximation to the reduced density matrix of the system. The adiabatic approximation has found widespread applications in studying geometric phases of open quantum systems~\cite{PhysRevA.73.062101,PhysRevA.76.052112} and in quantum algorithms subject to decoherence~\cite{PhysRevLett.95.250503}. Despite the great success of the adiabatic approximation, it remains reliable only under very stringent adiabatic conditions~\cite{PhysRevA.71.012331,PhysRevA.102.052215}, usually requiring the total evolution time to be sufficiently long. When this condition is not strictly satisfied, transitions between different Jordan blocks become unavoidable, which results in nonadiabatic effects. The adiabatic approximation therefore breaks down. Since few analytical treatments are currently available in this parameter regime, a natural question arises here: what corrections must be added to the adiabatic approximation for open quantum systems?

To address the above problem, we here propose the QAPT for open quantum systems. This method is inspired by the so-called higher-order adiabatic approximation method~\cite{Chang-PuSun1988,PhysRevD411318,PhysRevA.78.052508,PhysRevLett.104.170406} in closed quantum systems, which is a perturbative approach to solve time-dependent Schr\"{o}dinger equations. For closed quantum systems, by treating the adiabatic approximation as the zeroth-order term, the higher-order adiabatic approximation provides a power series expansion of the wave function in inverse powers of the total evolution time, capturing the nonadiabatic corrections order by order. In this paper, we extend the above idea to open quantum systems whose dynamics is governed by a time-convolutionless quantum master equation with a diagonalizable Liouvillian. By comparing QAPT predictions with exact numerical solutions and with predictions of the slow-driving perturbation theory (SDPT)~\cite{PhysRevLett.119.050601,PhysRevA.98.022315,Mandal_2016,PhysRevE.106.064119}, which is another perturbative method for master equations with slowly varying parameters, we show that our proposed QAPT method yields accurate predictions over the entire dynamical parameter regime. Moreover, applying the proposed QAPT to finite-time thermodynamic processes reveals a novel phenomenon of directional-anomaly-induced chiral quantum work~\cite{fei2026berryphaseinducedchiralitythermodynamics}, which is absent under the traditional adiabatic description.

This paper is organized as follows. Section~\ref{sec:2} introduces the superoperator formalism in Hilbert-Schmidt space~\cite{PhysRevA.71.012331,PhysRevA.102.052215}, upon which the whole formulation of QAPT is built. Section~\ref{sec:3} outlines the traditional adiabatic approximation in open quantum systems, which provides a natural foundation for our QAPT. Section~\ref{sec:4} develops the general theory of deriving the higher-order corrections to the traditional adiabatic approximation. We obtain a Sylvester-type recursion relation of these higher-order correction terms. In Sec.~\ref{sec:5} and Sec.~\ref{sec:6}, we elaborately discuss the scalar recursion for a non-degenerate Liouvillian spectrum and the matrix recursion for a degenerate Liouvillian spectrum, respectively. In Sec.~\ref{sec:7} and Sec.~\ref{sec:8}, we compare our results with the exact numerical solutions and with the SDPT, respectively. In Sec.~\ref{sec:9}, we apply our proposed QAPT to investigate the quantum work during finite-time thermodynamic processes. The main conclusion of this paper is summarized in Sec.~\ref{sec:10}. In three Appendices, we provide some supporting materials for the main text. Throughout this paper, unless otherwise stated, we set $\hbar=k_{\text{B}}=1$ for convenience.

\section{superoperator formalism in Hilbert-Schmidt space}\label{sec:2}

Let us consider an open quantum system on a $D$-dimensional Hilbert space, whose reduced dynamics is governed by the following convolutionless quantum master equation~\cite{PhysRevA.71.012331,PhysRevA.102.052215}
\begin{equation}
\frac{\mathrm{d}}{\mathrm{d}t}\rho(t)=\mathcal L_t[\rho(t)],
\label{1}
\end{equation}
where $\mathcal L_t[\cdot]$ denotes the dynamical generator associated with the dissipative dynamics. The expression of $\mathcal L_t[\cdot]$ is not addressed here, because our formulation is universal for its explicit form. Later, as some illustrative examples to demonstrate the effectiveness of our proposed method, we will consider $\mathcal L_t[\cdot]$ in the standard Lindblad form~\cite{10.1063/1.522979,Lindblad1976} as follows
\begin{equation}
\mathcal L_t[\cdot]
=-\mathrm{i}[\hat H(t),\cdot]+\frac12\sum_{n=0}^{D^{2}-1}\bigg{[}2\hat L_n(t)\,\cdot\,\hat L_n^\dagger(t)-\{\hat L_n^\dagger(t)\hat L_n(t),\cdot\}\bigg{]},
\label{2}
\end{equation}
where $\hat H(t)$ is the time-dependent Hamiltonian describing the unitary evolution of the bare system, and $\hat L_n(t)$ are the Lindblad dissipation operators describing the non-unitary evolution induced by the system-environment interaction.

For the sake of mathematical convenience, we here use the superoperator formalism, which is able to reexpress Eq.~\eqref{1} as a linear differential equation in the finite-dimensional Hilbert-Schmidt space~\cite{PhysRevA.71.012331,PhysRevA.102.052215}. To be more specific, we choose a time-independent matrix basis $\{\hat\sigma_n\}$ with $\hat\sigma_0=\mathds{1}_D$, where $\mathds{1}_n$ denotes the $n\times n$ identity matrix. The matrix basis satisfies $\mathrm{Tr}(\hat\sigma_n)=0$ for $n\geqslant1$ and $\mathrm{Tr}(\hat\sigma_m^\dagger\hat\sigma_n)=D\delta_{mn}$. Using this formalism, $\rho(t)$ can be written as $\rho(t)=(1/D)\sum_{n=0}^{D^2-1}\rho_n(t)\hat\sigma_n$ with $\rho_n(t)\equiv\mathrm{Tr}[\hat\sigma_n^\dagger\rho(t)]$. By introducing a $D^{2}$-dimensional vector $|\rho(t)\rangle\rangle\equiv[\rho_0(t),\rho_1(t),\ldots,\rho_{D^2-1}(t)]^{\mathrm T}$ and a $(D^{2}\times D^{2})$-dimensional Liouvillian superoperator $\mathbb L(t)$ with $\mathbb L_{ki}(t)\equiv(1/D)\mathrm{Tr}(\hat\sigma_k^\dagger\mathcal L_t[\hat\sigma_i])$, we can rewrite Eq.~\eqref{1} as
\begin{equation}
\frac{\mathrm{d}}{\mathrm{d}t}|\rho(t)\rangle\rangle=\mathbb L(t)|\rho(t)\rangle\rangle.
\label{3}
\end{equation}
Within this treatment, the Hilbert-Schmidt inner product for vectors $|\rho\rangle\rangle$ and $\langle\langle\varrho|$ is defined as $\langle \langle \varrho |\rho \rangle \rangle \equiv (1/D)\mathrm{Tr}(\varrho ^{\dagger}\rho )$, where the components of the conjugate vector $\langle\langle\varrho|$ are introduced as $\varrho_n\equiv\mathrm{Tr}(\varrho^{\dagger}\hat{\sigma}_n )$. In particular, for a two-level system, one commonly chooses the Pauli matrices, i.e., $\{\mathds{1}_2,\hat\sigma_x,\hat\sigma_y,\hat\sigma_z\}$, as the time-independent matrix basis.

Due to the non-Hermiticity of the Liouvillian superoperator, $\mathbb L(t)$ is generally not diagonalizable. But, by making use of a nonsingular similarity transformation $S(t)$, it can be expressed in the standard Jordan canonical form $\mathbb L_{\text{J}}(t)$ as follows~\cite{Axler2024}
\begin{equation}
\mathbb L_{\text{J}}(t)\equiv S^{-1}(t)\mathbb L(t)S(t)
=\bigoplus_{\alpha=0}^{N-1}J_\alpha(t),
\label{4}
\end{equation}
where
\begin{equation}
J_\alpha(t)=
\begin{bmatrix}
\lambda_\alpha(t)&1&0&\cdots&0\\
0&\lambda_\alpha(t)&1&\cdots&0\\
\vdots&\ddots&\ddots&\ddots&\vdots\\
0&\cdots&0&\lambda_\alpha(t)&1\\
0&\cdots&\cdots&0&\lambda_\alpha(t)
\end{bmatrix}_{d_\alpha\times d_\alpha},
\label{5}
\end{equation}
is a $d_\alpha$-dimensional block matrix associated with the eigenvalue $\lambda_\alpha(t)$ of $\mathbb L(t)$. From the above expression of $J_\alpha(t)$, one concludes that $\mathbb L(t)$ is diagonalizable if and only if all the Jordan blocks are one dimensional. The columns of $S(t)$ and the corresponding rows of $S^{-1}(t)$ define the right and the left generalized eigenvectors of $\mathbb L(t)$ associated with $J_\alpha(t)$, denoted by $|\mathcal D_\alpha^{(n_\alpha)}(t)\rangle\rangle$ and $\langle\langle\mathcal E_\alpha^{(n_\alpha)}(t)|$ with $n_\alpha=1,2,\ldots,d_\alpha$, respectively. These generalized eigenvectors satisfy the following generalized eigenvalue equations~\cite{PhysRevA.71.012331,PhysRevA.102.052215}
\begin{equation}\label{6}
\mathbb L(t)|\mathcal D_\alpha^{(n_\alpha)}(t)\rangle\rangle
=|\mathcal D_\alpha^{(n_\alpha-1)}(t)\rangle\rangle
+\lambda_\alpha(t)|\mathcal D_\alpha^{(n_\alpha)}(t)\rangle\rangle,
\end{equation}
\begin{equation}\label{7}
\langle\langle\mathcal E_\alpha^{(n_\alpha)}(t)|\mathbb L(t)
=\langle\langle\mathcal E_\alpha^{(n_\alpha+1)}(t)|
+\lambda_\alpha(t)\langle\langle\mathcal E_\alpha^{(n_\alpha)}(t)|,
\end{equation}
with $|\mathcal D_\alpha^{(0)}(t)\rangle\rangle$ and $\langle\langle\mathcal E_\alpha^{(d_\alpha+1)}(t)|$ being the vanishing vectors~\cite{PhysRevA.102.052215}. One easily checks that the sets of $\{|\mathcal D_\alpha^{(n_\alpha)}(t)\rangle\rangle\}$ and $\{\langle\langle\mathcal E_\alpha^{(n_\alpha)}(t)|\}$ obey the biorthonormality condition $\langle\langle\mathcal E_\beta^{(m_\beta)}(t)|\mathcal D_\alpha^{(n_\alpha)}(t)\rangle\rangle
=\delta_{\beta\alpha}\delta_{m_\beta n_\alpha}$ as well as the completeness condition $\sum_{\alpha=0}^{N-1}\sum_{n_\alpha=1}^{d_\alpha}
|\mathcal D_\alpha^{(n_\alpha)}(t)\rangle\rangle
\langle\langle\mathcal E_\alpha^{(n_\alpha)}(t)|=\mathds{1}_{D^2}$. Consequently, in terms of the right generalized eigenvectors $\{|\mathcal D_\alpha^{(n_\alpha)}(t)\rangle\rangle\}$, $|\rho(t)\rangle\rangle$ can be expressed as
\begin{equation}
|\rho(t)\rangle\rangle
=\sum_{\alpha=0}^{N-1}\sum_{n_\alpha=1}^{d_\alpha}
r_\alpha^{(n_\alpha)}(t)|\mathcal D_\alpha^{(n_\alpha)}(t)\rangle\rangle,
\label{8}
\end{equation}
where $r_\alpha^{(n_\alpha)}(t)=
\langle\langle\mathcal E_\alpha^{(n_\alpha)}(t)|\rho(t)\rangle\rangle$. However, Eq.~\eqref{8} is not the most convenient starting point for our QAPT, because different Jordan blocks may share the same eigenvalue, which means the Liouvillian spectral gap $\Delta_{\alpha\beta}(t)\equiv\lambda_\alpha(t)-\lambda_\beta(t)$ may vanish even when $\alpha \neq \beta$. To avoid this problem, we regroup all the Jordan blocks that share the same eigenvalue into a single generalized eigenspace $\mathcal{G}_\alpha\equiv \operatorname{span}\{|\mathcal{D}_\alpha^{(n_\alpha)}(t)\rangle\rangle
\}_{n_\alpha=1}^{d_\alpha}$. After this regrouping operation, the index $\alpha$ labels the distinct eigenvalues rather than the individual Jordan blocks. Now $J_\alpha$ denotes the direct sum of the Jordan blocks in $\mathcal G_\alpha$ and can be written as $J_\alpha=\lambda_\alpha \mathds{1}_{d_\alpha}+N_\alpha$ with $N_\alpha$ being the nilpotent part of $J_{\alpha}$. Denoting by $\nu_\alpha$ the longest Jordan-chain length in $\mathcal G_\alpha$, we have $N_\alpha^{\nu_\alpha}=0$. For convenience, we arrange the right generalized eigenvectors as the columns of a matrix and the left generalized eigenvectors as the rows of another matrix, which are denoted by
\begin{equation}
D_\alpha(t)=[|\mathcal D_\alpha^{(1)}(t)\rangle\rangle,|\mathcal D_\alpha^{(2)}(t)\rangle\rangle,\cdots,|\mathcal D_\alpha^{(d_\alpha)}(t)\rangle\rangle],
\label{9}
\end{equation}
and
\begin{equation}
E_\alpha(t)=[\langle\langle\mathcal E_\alpha^{(1)}(t)|,\langle\langle\mathcal E_\alpha^{(2)}(t)|,\cdots,\langle\langle\mathcal E_\alpha^{(d_\alpha)}(t)|]^{\mathrm{T}},
\label{10}
\end{equation}
respectively. We refer to $D_\alpha(t)$ and $E_\alpha(t)$ as the right and left frame matrices, whose dimensions are $D^2\times d_\alpha$ and $d_\alpha\times D^2$, respectively. One verifies that these frame matrices constitute a pair of biorthonormal frames, namely, $E_\alpha D_\alpha=\mathds{1}_{d_\alpha}$, $E_\alpha D_\beta=0_{d_\alpha\times d_\beta}$ for $\alpha\ne\beta$ and $\sum_{\alpha=0}^{N-1} D_\alpha E_\alpha=\mathds{1}_{D^2}$. In this new representation, $|\rho(t)\rangle\rangle$ is given by
\begin{equation}
|\rho(t)\rangle\rangle
=\sum_{\alpha=0}^{N-1}D_\alpha(t)|r_\alpha(t)\rangle\rangle,
\label{11}
\end{equation}
where $|r_\alpha(t)\rangle\rangle=E_\alpha(t)|\rho(t)\rangle\rangle$ and $N$ now counts distinct eigenvalues rather than individual Jordan blocks.

Before moving on to the next section, we need to emphasize that Eq.~\eqref{11} relies on the assumption that the distinct eigenvalues $\lambda_\alpha(t)$ do not cross, or equivalently, that the $\Delta_{\alpha\beta}(t)$ stay bounded away from zero for $\alpha\neq\beta$. This means the number and sizes of the Jordan blocks in each $\mathcal G_\alpha$ shall stay fixed during the whole evolution. Consequently, the dimensions $d_\alpha$ and the nilpotency index $\nu_\alpha$ are both fixed. If the Jordan structure changes, for example, through an eigenvalue crossing or an exceptional point, the assumptions underlying Eq.~\eqref{11} no longer hold. The above conditions also precisely delineate the range of applicability of our proposed QAPT in open quantum systems.

\section{Adiabatic approximation for open quantum systems}\label{sec:3}

We first revisit the concept of traditional adiabatic approximation in open quantum systems, which admits different formulations~\cite{PhysRevA.71.012331,PhysRevA.72.022328,Yi_2007}. Here, we adopt the definition of Ref.~\cite{PhysRevA.71.012331}, in which the couplings between instantaneous generalized eigenspaces associated with distinct eigenvalues are neglected. For an evolution of duration $T$, we introduce the rescaled time $s\equiv vt\in[0,1]$ with $v\equiv1/T$, and Eq.~\eqref{3} then becomes
\begin{equation}
v|\dot{\rho}(s) \rangle \rangle =\mathbb{L}(s)|\rho(s)\rangle \rangle \label{12},
\end{equation}
where the overdot denotes differentiation with respect to $s$. We consider large but finite $T$, with $v$ serving as the perturbative parameter~\cite{PhysRevA.78.052508}. Substituting Eq.~\eqref{11} into Eq.~\eqref{12}, projecting onto the instantaneous left frame $E_\alpha(s)$ and using the biorthonormality relation, one finds
\begin{equation}
v|\dot{r}_\alpha(s)\rangle\rangle
=[J_\alpha(s)-vA_{\alpha\alpha}(s)]|r_\alpha(s)\rangle\rangle
-v\sum_{\beta=0,\beta\ne\alpha}^{N-1}A_{\alpha\beta}(s)|r_\beta(s)\rangle\rangle,
\label{13}
\end{equation}
where $A_{\alpha\beta}(s)=E_\alpha(s)\dot D_\beta(s)$ are the generalized Berry connections~\cite{PhysRevA.73.062101}. The diagonal blocks $A_{\alpha\alpha}(s)$ govern the mixing within each generalized eigenspace $\mathcal{G}_{\alpha}$, whereas the off-diagonal blocks $A_{\alpha\beta}(s)$ couple distinct generalized eigenspaces.

So far, no approximation has been made. In principle, the exact evolution of $|\rho(s)\rangle \rangle$ can be numerically obtained by solving the coupled differential equations in Eq.~\eqref{13}. However, the numerical cost may be considerable when the Liouvillian is not sparse~\cite{PRXQuantum.5.020202}. We therefore seek an approximate yet  analytical solution. Neglecting all the interspace couplings of $A_{\alpha\beta}(s)$ in Eq.~\eqref{13} is the simplest and most straightforward choice, which yields the zeroth-order equation
\begin{equation}\label{14}
v|\dot{r}_\alpha(s)\rangle\rangle
\simeq[J_\alpha(s)-vA_{\alpha\alpha}(s)]|r_\alpha(s)\rangle\rangle.
\end{equation}
To analytically solve the above equation, for each generalized eigenspace $\mathcal{G}_{\alpha}$, we introduce a zeroth-order intrablock evolution operator $U_\alpha^{(0)}(s,0)$, so that the solution of Eq.~\eqref{14} can be written as
\begin{equation}
|r_\alpha(s)\rangle\rangle\simeq{U}_\alpha^{(0)}(s,0)|r_\alpha(0)\rangle\rangle,
\label{15}
\end{equation}
with the initial condition ${U}_\alpha^{(0)}(0,0)=\mathds{1}_{d_\alpha}$. The formal solution of the evolution operator reads
\begin{equation}\label{16}
{U}_\alpha^{(0)}(s,0)
=\mathcal T\exp\left\{
\int_{0}^{s}\left[\dfrac{{J}_\alpha(\xi)}{v}
-{A}_{\alpha\alpha}(\xi)\right]\mathrm{d}\xi
\right\},
\end{equation}
where $\mathcal T$ denotes the time-ordering operator. Using $J_\alpha(s)=\lambda_\alpha(s) \mathds{1}_{d_\alpha}+N_\alpha(s)$, we separate the dynamical phase factor from the intrablock evolution as
\begin{equation}\label{17}
{U}_\alpha^{(0)}(s,0)
=\exp\left[\dfrac{1}{v}\int_{0}^{s}\lambda_\alpha(\xi)\mathrm{d}\xi\right]
{w}_\alpha(s,0),
\end{equation}
where ${w}_\alpha(s,0)$ satisfies
\begin{equation}
\dot{w}_\alpha(s,0)
=\bigg{[}\dfrac{{N}_\alpha}{v}-{A}_{\alpha\alpha}(s)\bigg{]}{w}_\alpha(s,0),
\label{18}
\end{equation}
with the initial condition ${w}_\alpha(0,0)=\mathds{1}_{d_\alpha}$. Then the zeroth-order adiabatic solution reads
\begin{equation}
|\rho^{(0)}(s)\rangle\rangle
=\sum_{\alpha=0}^{N-1}D_\alpha(s)U_\alpha^{(0)}(s,0)|r_\alpha(0)\rangle\rangle .
\label{19}
\end{equation}

For a non-degenerate Liouvillian spectrum, we have $N_{\alpha}=0$, $d_{\alpha}=1$ and $D_{\alpha}(s)=|\mathcal{D}_{\alpha}(s)\rangle\rangle$. In this case, Eq.~\eqref{18} yields ${w}_\alpha(s,0)=\exp[-\int_{0}^{s}\Omega_{\alpha\alpha}(\xi)\text{d}\xi]$, where $\Omega_{\alpha\beta}(s)\equiv\langle\langle \mathcal{E}_{\alpha}(s)|\dot{\mathcal{D}}_{\beta}(s)\rangle\rangle$ is the generalized Berry connection. Equation~\eqref{19} then reduces to
\begin{equation}
|\rho^{(0)}(s)\rangle\rangle
= \sum_{\alpha=0}^{N-1} \exp\left[\dfrac{1}{v}\int_{0}^{s}\lambda_\alpha(\xi)\mathrm{d}\xi\right]\exp\left[-\int_{0}^{s}\Omega_{\alpha\alpha}(\xi)\text{d}\xi\right]r_\alpha(0)|\mathcal{D}_{\alpha}(s)\rangle\rangle,
\label{20}
\end{equation}
where $r_{\alpha}(0)=\langle\langle\mathcal{E}_{\alpha}(0)|\rho(0)\rangle\rangle$. This expression recovers the adiabatic approximation in Refs.~\cite{PhysRevA.71.012331,PhysRevA.102.052215}. At the initial time $s=0$, the above expression reduces to $|\rho^{(0)}(0)\rangle\rangle=|\rho(0)\rangle\rangle$, which automatically satisfies the prescribed initial condition. When the effect of off-diagonal blocks $A_{\alpha\beta}(s)$ is considered, transitions between different instantaneous eigenspaces lead to the breakdown of the adiabatic approximation.

\section{higher-order corrections: General formulation}\label{sec:4}

\begin{figure}[!htbp]
\centering
\includegraphics[width=0.75\linewidth]{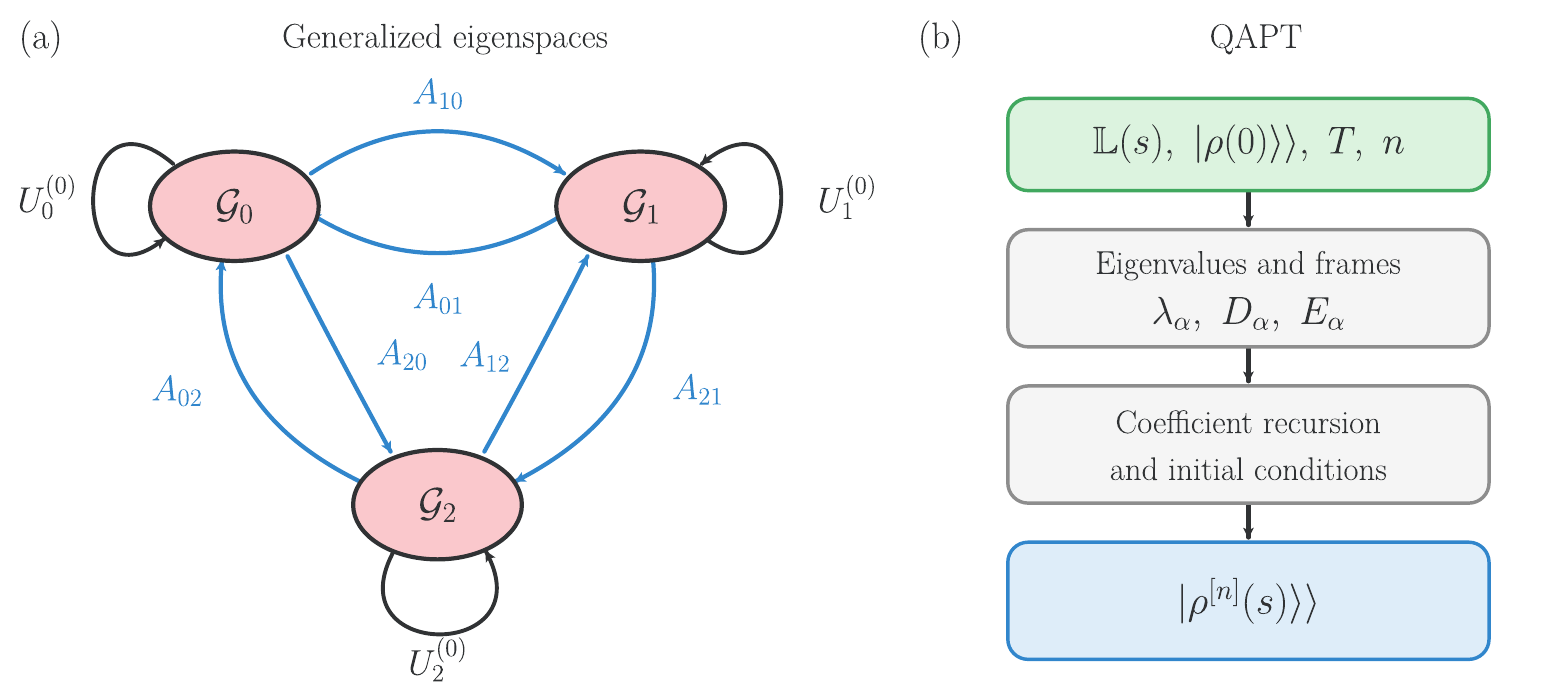}
\caption{Schematic illustration of the QAPT for open quantum systems.
(a) Distinct Liouvillian eigenvalues define the generalized eigenspaces $\mathcal G_\alpha$. The dark-gray loops $U_\alpha^{(0)}$ represent propagation within each subspace, while the paired blue arrows distinguish the two directions between subspaces. The arrow from $\mathcal G_\beta$ to $\mathcal G_\alpha$ is labeled by the corresponding generalized Berry-connection block $A_{\alpha\beta}=E_\alpha\dot D_\beta$. All arrows indicate interspace couplings. (b) The Liouvillian superoperator $\mathbb L(s)$, the initial Hilbert-Schmidt vector $|\rho(0)\rangle\rangle$, the driving duration $T$, and the truncation order $n$ together determine the workflow for constructing the QAPT. The output $|\rho^{[n]}(s)\rangle\rangle$ is the approximation through the order $v^n$. The scalar and matrix recursions for a diagonalizable Liouvillian are developed in Secs.~\ref{sec:5} and~\ref{sec:6}, respectively.}
\label{fig:method-overview}
\end{figure}

Next, we seek a systematic expansion of $|\rho(s)\rangle\rangle$ in powers of $v$, which can incorporate the interspace couplings. Motivated by an analogous approach developed for closed quantum systems in Refs.~\cite{PhysRevA.78.052508,PhysRevLett.104.170406} (see Appendix~\ref{app:A}), we employ the ansatz $|\rho(s)\rangle\rangle=\sum_{p=0}^{\infty}v^p |\rho^{(p)}(s)\rangle\rangle$, where
\begin{equation}
|\rho^{(p)}(s)\rangle\rangle
=
\sum_{\alpha,\beta=0}^{N-1}
D_\alpha(s)
R_{\alpha\beta}^{(p)}(s)
U_\beta^{(0)}(s,0)
|r_\beta^{\mathrm{ref}}\rangle\rangle
\label{21}
\end{equation}
is the $p$th-order QAPT correction to $|\rho(s)\rangle\rangle$, with the zeroth-order term given by Eq.~\eqref{19}. Here, $R_{\alpha\beta}^{(p)}(s)$ is a $d_\alpha\times d_\beta$ coefficient matrix describing the \(p\)th-order contribution from $\mathcal{G}_\beta$ to $\mathcal{G}_{\alpha}$. The normalized reference vector $|r_\beta^{\mathrm{ref}}\rangle\rangle$ is introduced to incorporate the prescribed initial state into the coefficient matrices. The choice of the reference vector and the corresponding initial-state conditions are specified in Sec.~\ref{subsec:4C}.

Substituting Eq.~\eqref{21} into Eq.~\eqref{13} and matching equal powers of $v$, we obtain  $J_\alpha(s)R_{\alpha\beta}^{(0)}(s)-R_{\alpha\beta}^{(0)}(s) J_\beta(s)=0$ at zeroth order $v^{0}$. At order $v^{p+1}$ with $p\geqslant0$, the coefficient matrices satisfy the following recursion relation
\begin{equation}\label{22}
\mathcal{S}_{\alpha\beta}\bigg{(}R_{\alpha\beta}^{(p+1)}(s)\bigg{)}=\dot{R}_{\alpha\beta}^{(p)}(s)+\sum_{\gamma=0}^{N-1}{A}_{\alpha\gamma}(s){R}_{\gamma\beta}^{(p)}(s)-{R}_{\alpha\beta}^{(p)}(s){A}_{\beta\beta}(s),
\end{equation}
where the Sylvester superoperator is defined by~\cite{Dincic2019}
\begin{equation}
\mathcal S_{\alpha\beta}({X})\equiv{J}_\alpha(s) {X}-{X}{J}_\beta(s),
\label{23}
\end{equation}
which acts linearly on $d_\alpha\times d_\beta$ matrices $X$. Eq.~\eqref{22} relates the coefficient matrices ${R}_{\alpha\beta}^{(p)}(s)$ at successive orders. This result therefore provides the recursion from which all the higher-order corrections can be determined order by order. The coefficient matrices $R_{\alpha\beta}^{(p+1)}(s)$ can be obtained by applying the inverse superoperator $\mathcal{S}_{\alpha\beta}^{-1}$ to the right-hand side of Eq.~\eqref{22}. However, the invertibility of $\mathcal S_{\alpha\beta}$ depends on whether $J_\alpha$ and $J_\beta$ share a common eigenvalue. We therefore consider the off-diagonal and diagonal coefficient matrices separately.

\subsection{\texorpdfstring{Off-diagonal coefficient matrices}{Off-diagonal coefficients}}\label{subsec:4A}

For $\alpha\neq\beta$, $\mathcal{S}_{\alpha\beta}$ is invertible~\cite{Rosenblum1956} and its inverse is given by (see Appendix~\ref{app:B} for details)
\begin{equation}
\mathcal{S}_{\alpha\beta}^{-1}(X)
=\displaystyle \sum_{k=0}^{\nu_\alpha-1}
\displaystyle \sum_{l=0}^{\nu_\beta-1}
(-1)^k
\binom{k+l}{k}
\dfrac{N_\alpha^k X N_\beta^l}{\Delta_{\alpha\beta}^{k+l+1}}.
\label{24}
\end{equation}
Applying Eq.~\eqref{24} to Eq.~\eqref{22}, we find the off-diagonal coefficient matrices ${R}_{\alpha\beta}^{(p+1)}(s)$ are given by
\begin{equation}
{R}_{\alpha\beta}^{(p+1)}(s)=\mathcal S_{\alpha\beta}^{-1}\left(\dot{R}_{\alpha\beta}^{(p)}(s)+{A}_{\alpha\alpha}(s){R}_{\alpha\beta}^{(p)}(s)-{R}_{\alpha\beta}^{(p)}(s){A}_{\beta\beta}(s)+\sum_{\gamma=0,\gamma\ne\alpha}^{N-1}
{A}_{\alpha\gamma}(s){R}_{\gamma\beta}^{(p)}(s)\right),
\label{25}
\end{equation}
which algebraically determines the $(p+1)$th-order off-diagonal coefficient matrices from the $p$th-order ones.

\subsection{\texorpdfstring{Diagonal coefficient matrices}{Diagonal coefficients}}\label{subsec:4B}

For $\alpha=\beta$, the Sylvester superoperator reduces to $\mathcal S_{\alpha\alpha}(X)=[N_\alpha,X]$ and is singular. Instead of inverting the Sylvester superoperator, we set $\beta=\alpha$ in Eq.~\eqref{22} which leads to 
\begin{equation}
[N_\alpha,R_{\alpha\alpha}^{(p+1)}(s)]=\dot R_{\alpha\alpha}^{(p)}(s)+[A_{\alpha\alpha}(s),R_{\alpha\alpha}^{(p)}(s)]+\sum_{\gamma=0,\gamma\ne\alpha}^{N-1}A_{\alpha\gamma}(s)R_{\gamma\alpha}^{(p)}(s).
\label{26}
\end{equation}
When $\mathbb{L}(s)$ is diagonalizable, one has $N_\alpha=0$. Equation~\eqref{26} then reduces to 
\begin{equation}
\dot R_{\alpha\alpha}^{(p)}(s)+[A_{\alpha\alpha}(s),R_{\alpha\alpha}^{(p)}(s)]=-\sum_{\gamma=0,\gamma\ne\alpha}^{N-1}A_{\alpha\gamma}(s)R_{\gamma\alpha}^{(p)}(s).
\label{27}
\end{equation}
Once the off-diagonal coefficient matrices $R_{\gamma\alpha}^{(p)}(s)$ are known from Eq.~\eqref{25}, Eq.~\eqref{27} can be analytically solved. More specifically, we introduce a $d_{\alpha}\times d_{\alpha}$ matrix $w_\alpha(s,0)$, which satisfies $\dot w_\alpha(s,0)=-A_{\alpha\alpha}(s)w_\alpha(s,0)$ with $w_\alpha(0,0)=\mathds{1}_{d_\alpha}$. Differentiating the term of $w_\alpha^{-1}(s,0)R_{\alpha\alpha}^{(p)}(s)w_\alpha(s,0)$ and using Eq.~\eqref{27}, one has
\begin{equation}\label{28}
\begin{aligned}
\frac{\mathrm{d}}{\mathrm{d}s} [w_\alpha^{-1}(s,0) R_{\alpha\alpha}^{(p)}(s) w_\alpha(s,0)]
&=w_\alpha^{-1}(s,0) \bigg{[} \frac{\mathrm{d}}{\mathrm{d}s} R_{\alpha\alpha}^{(p)}(s) + [A_{\alpha\alpha}(s), R_{\alpha\alpha}^{(p)}(s)] \bigg{]} w_\alpha(s,0) \\
&=-\sum_{\gamma=0,\gamma\neq\alpha}^{N-1} w_\alpha^{-1}(s,0) A_{\alpha\gamma}(s) R_{\gamma\alpha}^{(p)}(s) w_\alpha(s,0).
\end{aligned}
\end{equation}
Integrating the above equation from $0$ to $s$ on both sides, we obtain
\begin{equation}
R_{\alpha\alpha}^{(p)}(s)=w_\alpha(s,0)
\left[R_{\alpha\alpha}^{(p)}(0)
-\sum_{\gamma=0,\gamma\ne\alpha}^{N-1}\int_0^s
w_\alpha^{-1}(\xi,0)A_{\alpha\gamma}(\xi)
R_{\gamma\alpha}^{(p)}(\xi)w_\alpha(\xi,0)\,\mathrm{d}\xi\right]
w_\alpha^{-1}(s,0).
\label{29}
\end{equation}
Once the integration constants $R_{\alpha\alpha}^{(p)}(0)$ are determined by the prescribed initial state, $R_{\alpha\alpha}^{(p)}(s)$ are fully specified. We now turn to initial-state conditions.

\subsection{Initial-state conditions}\label{subsec:4C}

The other essential ingredient in constructing the higher-order corrections is a self-consistent choice of initial-state conditions. On the one hand, the zeroth-order term must reproduce the zeroth-order adiabatic solution in Eq.~\eqref{19}. On the other hand, all higher-order corrections $|\rho^{(p)}(s)\rangle \rangle$ with $p\geqslant1$ must vanish at $s=0$. These requirements ensure that the QAPT preserves the prescribed initial state at any truncation order. Here, we choose the same reference vector $|r^{\mathrm{ref}}\rangle\rangle=(1,0,\ldots,0)^{\mathrm T}\in\mathbb C^m$ for all eigenspaces.

Since the dimensions $d_{\alpha}$ of the generalized eigenspaces may differ, we embed every block into an $m\times m$ matrix by zero padding with $m\equiv\max_\alpha d_\alpha$, so that matrix calculations can be performed in a common dimension. Specifically, each coefficient vector is extended to length $m$ by appending zeros, while $D_\alpha(s)$ and $E_\alpha(s)$ are extended to $D^2\times m$ and $m\times D^2$ by appending zero columns and zero rows, respectively. Likewise, the generalized Berry connection $A_{\alpha\beta}(s)$ is embedded into an $m\times m$ matrix that coincides with $E_{\alpha}(s)\dot{D}_{\beta}(s)$ in its first $d_{\alpha}$ rows and $d_{\beta}$ columns, and vanishes elsewhere. Given $w_\alpha(0,0)=\mathds{1}_m$, $w_\alpha(s,0)$ acts as the identity on the added components. We retain the previous symbols for notational uniformity. These zero-padded entries do not affect physical results.

When $\mathbb{L}(s)$ is diagonalizable, the condition of $J_\alpha(s)R_{\alpha\beta}^{(0)}(s)-R_{\alpha\beta}^{(0)}(s) J_\beta(s)=0$  reduces to $\Delta_{\alpha\beta}(s)R_{\alpha\beta}^{(0)}(s)=0$. Since $\Delta_{\alpha\beta}(s)\neq0$ for $\alpha\neq\beta$, one finds $R_{\alpha\beta}^{(0)}(s)=0$, which implies all off-diagonal coefficient matrices vanish. Equation~\eqref{29} therefore reduces to $R_{\alpha\alpha}^{(0)}(s)=w_\alpha(s,0)R_{\alpha\alpha}^{(0)}(0)w_\alpha^{-1}(s,0)$. Substituting this expression into Eq.~\eqref{21}, we obtain 
\begin{equation}
|\rho^{(0)}(s)\rangle\rangle
=\sum_{\alpha=0}^{N-1}D_\alpha(s)U_\alpha^{(0)}(s,0)
R_{\alpha\alpha}^{(0)}(0)|r^{\mathrm{ref}}\rangle\rangle,
\label{30}
\end{equation}
from which one sees the adiabatic solution can be naturally recovered by choosing $R_{\alpha\alpha}^{(0)}(0)=|r_\alpha(0)\rangle\rangle\langle\langle r^{\mathrm{ref}}|\equiv R_\alpha(0)$. Thus, the zeroth-order coefficient matrices are determined by
\begin{equation}
R_{\alpha\beta}^{(0)}(s)
=\delta_{\alpha\beta}w_\alpha(s,0)
R_\alpha(0)
w_\alpha^{-1}(s,0).
\label{31}
\end{equation}
At the same time, we require all higher-order corrections to vanish at $s=0$. From Eq.~\eqref{21}, one sees this requirement can be satisfied by choosing
\begin{equation}
R_{\alpha\alpha}^{(p)}(0)
=-\sum_{\beta=0,\beta\ne\alpha}^{N-1}R_{\alpha\beta}^{(p)}(0)
\label{32}
\end{equation}
for $p\geqslant1$. Eqs.~\eqref{31} and~\eqref{32} are the initial-state conditions for coefficient matrices, which completes our proposed QAPT. For the special case of $m=1$, corresponding to a non-degenerate Liouvillian spectrum, Eqs.~\eqref{31} and~\eqref{32} respectively reduce to
\begin{equation}
r_{\alpha\beta}^{(0)}(s)=r_{\alpha\beta}^{(0)}(0)=\delta_{\alpha\beta}r_\beta(0),
\label{33}
\end{equation}
and
\begin{equation}
r_{\alpha\alpha}^{(p)}(0)=-\sum_{\beta=0,\beta\ne\alpha}^{N-1}r_{\alpha\beta}^{(p)}(0).
\label{34}
\end{equation}

The whole flowchart of our proposed QAPT is summarized in Fig.~\ref{fig:method-overview}: (i) starting from Eq.~\eqref{31}, we use Eq.~\eqref{25} to determine the $(p+1)$th-order off-diagonal coefficient matrices from the $p$th-order coefficient matrices; (ii) using their initial values and Eq.~\eqref{32}, we derive the expression of $R_{\alpha\alpha}^{(p+1)}(0)$; (iii) from which the $(p+1)$th-order diagonal coefficient matrices can be derived from Eq.~\eqref{29}. Repeating these steps through order $n$, the approximate solution of $|\rho(s)\rangle\rangle$ from our QAPT is given by $|\rho^{[n]}(s)\rangle\rangle\equiv\sum_{p=0}^{n}v^p|\rho^{(p)}(s)\rangle\rangle$.

\section{Scalar recursion}\label{sec:5}

For a non-degenerate Liouvillian spectrum, $d_\alpha=m=1$ for all $\alpha$. The reference vector $|r^{\mathrm{ref}}\rangle\rangle$ reduces to unity, and the frame matrices $D_{\alpha}(s)$ and $E_{\alpha}(s)$ reduce to the right and left instantaneous eigenvectors $|\mathcal D_\alpha(s)\rangle\rangle$ and $\langle\langle\mathcal E_\alpha(s)|$, respectively. Consequently, the matrices $R_{\alpha\beta}^{(p)}(s)$ and $A_{\alpha\beta}(s)$ become scalars $r_{\alpha\beta}^{(p)}(s)$ and $\Omega_{\alpha\beta}(s)$, respectively. With all these reductions, Eq.~\eqref{25} becomes 
\begin{equation}
\label{35}
r_{\alpha \beta}^{(p+1)}(s) = \dfrac{1}{\Delta_{\alpha\beta}(s)}
  \left\{
    \dot{r}_{\alpha\beta}^{(p)}(s)
    + [ \Omega_{\alpha\alpha}(s) - \Omega_{\beta\beta}(s) ] r_{\alpha\beta}^{(p)}(s)
    + \sum_{\gamma=0,\gamma\ne\alpha}^{N-1}
      \Omega_{\alpha\gamma}(s) r_{\gamma\beta}^{(p)}(s)
  \right\},
\end{equation}
and Eq.~\eqref{27} is simplified to
\begin{equation}
\label{36}
\dot{r}_{\alpha\alpha}^{(p)}(s) =
  -\sum_{\gamma=0,\gamma\ne\alpha}^{N-1}
    \Omega_{\alpha\gamma}(s) r_{\gamma\alpha}^{(p)}(s).
\end{equation}
Accordingly, the $p$th-order corrections take the following scalar form
\begin{equation}\label{37}
|\rho^{(p)}(s)\rangle\rangle
=\sum_{\alpha,\beta=0}^{N-1}
\exp\!\left[
\frac{1}{v}\int_0^s\lambda_\beta(\xi)\,\mathrm{d}\xi
\right]
\exp\!\left[
-\int_0^s\Omega_{\beta\beta}(\xi)\,\mathrm{d}\xi
\right]
r_{\alpha\beta}^{(p)}(s)\,
|\mathcal D_\alpha(s)\rangle\rangle .
\end{equation}

Now we are able to determine the first-order correction. Setting $p=0$ in Eq.~\eqref{35} and using Eq.~\eqref{33}, we find the first-order off-diagonal coefficient is given by
\begin{equation}
    r_{\alpha\beta}^{(1)}(s) = \dfrac{\Omega_{\alpha\beta}(s)}{\Delta_{\alpha\beta}(s)} r_\beta(0).
    \label{38}
\end{equation}
Substituting Eq.~\eqref{38} into Eq.~\eqref{36}, we obtain the first-order diagonal coefficient as
\begin{equation}
    r_{\alpha\alpha}^{(1)}(s) = \displaystyle \sum_{\beta=0,\beta \ne \alpha}^{N-1}
    r_\alpha(0) \displaystyle \int_0^{s} \dfrac{\Omega_{\alpha\beta}(s') \Omega_{\beta\alpha}(s')}{\Delta_{\alpha\beta}(s')} \mathrm{d}s'
    + r_{\alpha\alpha}^{(1)}(0), \label{39}
\end{equation}
where $r_{\alpha\alpha}^{(1)}(0)$ is determined by Eqs.~\eqref{34} and \eqref{38} as
\begin{equation}
    r_{\alpha\alpha}^{(1)}(0) = -\displaystyle \sum_{\beta=0,\beta \ne \alpha}^{N-1} r_{\alpha\beta}^{(1)}(0)
    = -\displaystyle \sum_{\beta=0,\beta \ne \alpha}^{N-1} r_\beta(0) \dfrac{\Omega_{\alpha\beta}(0)}{\Delta_{\alpha\beta}(0)}.
    \label{40}
\end{equation}
Combining the above results, we find the first-order correction to $|\rho(s)\rangle\rangle$ as
\begin{equation}
\begin{aligned}
|\rho^{(1)}(s)\rangle\rangle
={}&
\sum^{N-1}_{\alpha,\beta=0,\beta\ne\alpha}
\exp\!\left[\dfrac{1}{v}\int_0^s \lambda_\beta(\xi)\,\mathrm{d}\xi\right]
\exp\!\left[-\int_0^s \Omega_{\beta\beta}(\xi)\,\mathrm{d}\xi\right]
\dfrac{\Omega_{\alpha\beta}(s)}{\Delta_{\alpha\beta}(s)}
r_\beta(0)|\mathcal{D}_\alpha(s)\rangle\rangle \\
&-\sum^{N-1}_{\alpha,\beta=0,\beta\ne\alpha}
\exp\!\left[\dfrac{1}{v}\int_0^s \lambda_\alpha(\xi)\,\mathrm{d}\xi\right]
\exp\!\left[-\int_0^s \Omega_{\alpha\alpha}(\xi)\,\mathrm{d}\xi\right]
\dfrac{\Omega_{\alpha\beta}(0)}{\Delta_{\alpha\beta}(0)}
r_\beta(0)|\mathcal{D}_\alpha(s)\rangle\rangle \\
&+\sum^{N-1}_{\alpha,\beta=0,\beta\ne\alpha}
\exp\!\left[\dfrac{1}{v}\int_0^s \lambda_\alpha(\xi)\,\mathrm{d}\xi\right]
\exp\!\left[-\int_0^s \Omega_{\alpha\alpha}(\xi)\,\mathrm{d}\xi\right]
\mathcal{J}_{\alpha\beta}(s)
r_\alpha(0)|\mathcal{D}_\alpha(s)\rangle\rangle ,
\end{aligned} \label{41}
\end{equation}
where $\mathcal{J}_{\alpha\beta}(s)\equiv\int_0^s\Omega_{\alpha\beta}(s')\,\Omega_{\beta\alpha}(s')/\Delta_{\alpha\beta}(s')\,\mathrm{d}s'$. The three terms in the above expression have clear physical interpretations: the first line in Eq.~\eqref{41} describes transitions between different instantaneous eigenspaces; the second line represents a boundary correction that exactly cancels the first contribution at $s=0$, thereby preserving the prescribed initial state; the third line accounts for return transitions to the original eigenspace via an intermediate eigenspace.

Substituting Eqs.\eqref{38}--\eqref{40} into Eq.~\eqref{35} with $p=1$, we find the second-order off-diagonal coefficient is given by
\begin{equation}
\begin{aligned}
r_{\alpha\beta}^{(2)}(s)
=& \dfrac{r_\beta(0)}{\Delta_{\alpha\beta}}
   \dfrac{\mathrm{d}}{\mathrm{d}s}\left[\dfrac{\Omega_{\alpha\beta}(s)}{\Delta_{\alpha\beta}(s)}\right]
 + \dfrac{r_\beta(0)}{\Delta_{\alpha\beta}} \left[\Omega_{\alpha\alpha}(s) - \Omega_{\beta\beta}(s)\right] \dfrac{\Omega_{\alpha\beta}(s)}{\Delta_{\alpha\beta}(s)} \\
&+ \dfrac{r_\beta(0)}{\Delta_{\alpha\beta}} \sum^{N-1}_{\gamma=0, \gamma \ne \alpha,\beta} \dfrac{\Omega_{\alpha\gamma}(s)\Omega_{\gamma\beta}(s)}{\Delta_{\gamma\beta}(s)}
 + \dfrac{r_\beta(0)}{\Delta_{\alpha\beta}} \Omega_{\alpha\beta}(s) \sum^{N-1}_{\gamma=0, \gamma \ne \beta} \mathcal{J}_{\beta\gamma}(s) \\
&- \dfrac{1}{\Delta_{\alpha\beta}} \Omega_{\alpha\beta}(s) \sum^{N-1}_{\gamma=0, \gamma \ne \beta} \dfrac{\Omega_{\beta\gamma}(0)}{\Delta_{\beta\gamma}(0)} r_\gamma(0).
\end{aligned} \label{42}
\end{equation}
Meanwhile, integrating Eq.~\eqref{36} with respect to $s$ and using Eq.~\eqref{42}, the second-order diagonal coefficient reads
\begin{equation}\label{43}
    r_{\alpha\alpha}^{(2)}(s) = -\displaystyle \sum_{\beta=0,\beta \ne \alpha}^{N-1} \displaystyle \int_0^{s} \mathrm{d}s' \,
    \Omega_{\alpha\beta}(s') r_{\beta\alpha}^{(2)}(s') + r_{\alpha\alpha}^{(2)}(0),
\end{equation}
where $r_{\alpha\alpha}^{(2)}(0)$ is obtained from Eqs.~\eqref{42} and~\eqref{34} with the off-diagonal coefficients evaluated at $s=0$.

The preceding results hold for arbitrary initial states. A case of particular interest is when the system is initially prepared in the unique instantaneous steady state $|\rho(0)\rangle\rangle=|\mathcal{D}_0(0)\rangle\rangle$ satisfying $\mathbb{L}(s)|\mathcal{D}_{0}(s)\rangle\rangle=0$. Such an initial state has important applications in many physical scenarios~\cite{Vaikuntanathan_2009,10.1063/5.0095549,PhysRevLett.121.040602,PhysRevLett.132.190401}, including the finite-time thermodynamic processes considered in Sec.~\ref{sec:9}. Therefore, we here give the coefficients for the instantaneous steady state. For this initial state, $\lambda_0(s)=0$, $r_\beta(0)=\delta_{\beta0}$ and $\Omega_{0\beta}(s)=0$. Consequently, $|\mathcal{D}_0(s)\rangle\rangle=|\rho^{(0)}(s)\rangle\rangle$, and Eq.~\eqref{41} reduces to
\begin{equation}
\lvert\rho^{(1)}(s)\rangle\rangle = \sum_{\alpha=1}^{N-1} r_{\alpha 0}^{(1)}(s) \lvert \mathcal{D}_\alpha(s)\rangle\rangle + \sum_{\alpha=1}^{N-1} \exp\left[\dfrac{1}{v}\int_0^s \lambda_\alpha(\xi)\,\mathrm{d}\xi\right] \exp\left[-\int_0^s \Omega_{\alpha\alpha}(\xi)\,\mathrm{d}\xi\right] r_{\alpha \alpha}^{(1)}(s) \lvert \mathcal{D}_\alpha(s)\rangle\rangle,
\label{44}
\end{equation}
where the first-order coefficients are
\begin{equation}
r_{\alpha\beta}^{(1)}(s)=
\begin{cases}
\dfrac{\Omega_{\alpha0}(s)}{\lambda_\alpha(s)}, & \beta=0,\ \alpha\neq0,\\[8pt]
-\dfrac{\Omega_{\alpha0}(0)}{\lambda_\alpha(0)}, & \alpha=\beta\neq0,\\[8pt]
0, & \text{otherwise}.
\end{cases}
\label{45}
\end{equation}
The second-order coefficients are
\begin{equation}
r_{\alpha\beta}^{(2)}(s)=
\begin{cases}
\displaystyle
\dfrac{1}{\lambda_\alpha(s)}
\left\{
\dfrac{\mathrm d}{\mathrm ds}
\left[
\dfrac{\Omega_{\alpha0}(s)}{\lambda_\alpha(s)}
\right]
+\Omega_{\alpha\alpha}(s)
\dfrac{\Omega_{\alpha0}(s)}{\lambda_\alpha(s)}
+\sum_{\gamma=1,\gamma\ne\alpha}^{N-1}
\dfrac{\Omega_{\alpha\gamma}(s)\Omega_{\gamma0}(s)}
{\lambda_\gamma(s)}
\right\},
&
\beta=0,\ \alpha\ne0,
\\[14pt]
\displaystyle
-r_{\alpha0}^{(2)}(0)
+\sum_{\mu=1,\mu\ne\alpha}^{N-1}
\dfrac{\Omega_{\alpha\mu}(0)\Omega_{\mu0}(0)}
{\Delta_{\alpha\mu}(0)\lambda_\mu(0)}
-\dfrac{\Omega_{\alpha0}(0)}{\lambda_\alpha(0)}
\sum_{\mu=0,\mu\ne\alpha}^{N-1}
\int_0^s
\dfrac{\Omega_{\alpha\mu}(\xi)\Omega_{\mu\alpha}(\xi)}
{\Delta_{\alpha\mu}(\xi)}
\,\mathrm d\xi,
&
\alpha=\beta\ne0,
\\[14pt]
\displaystyle
-\dfrac{\Omega_{\alpha\beta}(s)}{\Delta_{\alpha\beta}(s)}
\dfrac{\Omega_{\beta0}(0)}{\lambda_\beta(0)},
&
\beta\ne0,\ \alpha\ne\beta,
\\[10pt]
0,
&
\text{otherwise}.
\end{cases}
\label{46}
\end{equation}
These expressions will be utilized in Sec.~\ref{sec:9}.

\section{Matrix recursion}\label{sec:6}

In this section, we specialize the general recursion relation to the case of diagonalizable Liouvillian with degenerate eigenspaces, in which $N_\alpha=0$, but $d_\alpha$ may exceed unity. Compared with the non-degenerate case discussed in Sec.~\ref{sec:5}, the degenerate case presents an additional complication: the coefficients are matrices, so the scalar operations used in Sec.~\ref{sec:5}, such as freely commuting two coefficients, are no longer applicable. However, the general procedure for dealing with the recursion relation is nonetheless unchanged: the off-diagonal coefficients are still determined algebraically from Eq.~\eqref{25} and the diagonal coefficients can be obtained from Eq.~\eqref{29}.

Substituting Eq.~\eqref{31} into Eq.~\eqref{25} yields the first-order off-diagonal coefficient matrices
\begin{equation}
R_{\alpha\beta}^{(1)}(s)=\frac{A_{\alpha\beta}(s)}{\Delta_{\alpha\beta}(s)}
w_\beta(s,0)R_\beta(0)w_\beta^{-1}(s,0).
\label{47}
\end{equation}
Evaluating Eq.~\eqref{47} at $s=0$ and applying Eq.~\eqref{32}, we obtain
\begin{equation}
R_{\alpha\alpha}^{(1)}(0)
=-\sum_{\beta=0,\beta\ne\alpha}^{N-1}
\frac{A_{\alpha\beta}(0)}{\Delta_{\alpha\beta}(0)}
R_\beta(0).
\label{48}
\end{equation}
Equation~\eqref{29} then gives the first-order diagonal coefficient matrices as
\begin{equation}
R_{\alpha\alpha}^{(1)}(s)
=w_\alpha(s,0)\left[
R_{\alpha\alpha}^{(1)}(0)
+\sum_{\beta=0,\beta\ne\alpha}^{N-1}
\mathcal J_{\alpha\beta}(s)
R_\alpha(0)\right]
w_\alpha^{-1}(s,0),
\label{49}
\end{equation}
where $\mathcal J_{\alpha\beta}(s)=\int_0^sw_\alpha^{-1}(\xi,0)A_{\alpha\beta}(\xi)A_{\beta\alpha}(\xi)w_\alpha(\xi,0)/\Delta_{\alpha\beta}(\xi)\,\mathrm d\xi$. Finally, inserting Eqs.~\eqref{47}--\eqref{49} into Eq.~\eqref{21} and eliminating the reference vectors with $R_\beta(0)|r^{\mathrm{ref}}\rangle\rangle=|r_\beta(0)\rangle\rangle$, we finally find
\begin{equation}
\begin{aligned}
|\rho^{(1)}(s)\rangle\rangle
={}&\sum_{\alpha,\beta=0,\alpha\ne\beta}^{N-1}
D_\alpha(s)\frac{A_{\alpha\beta}(s)}{\Delta_{\alpha\beta}(s)}
U_\beta^{(0)}(s,0)|r_\beta(0)\rangle\rangle\\
&-\sum_{\alpha,\beta=0,\alpha\ne\beta}^{N-1}
D_\alpha(s)U_\alpha^{(0)}(s,0)
\frac{A_{\alpha\beta}(0)}{\Delta_{\alpha\beta}(0)}|r_\beta(0)\rangle\rangle\\
&+\sum_{\alpha,\beta=0,\alpha\ne\beta}^{N-1}
D_\alpha(s)U_\alpha^{(0)}(s,0)
\mathcal J_{\alpha\beta}(s)|r_\alpha(0)\rangle\rangle.
\end{aligned}
\label{50}
\end{equation}
The three terms in Eq.\eqref{50} retain the physical interpretations discussed in Sec.\ref{sec:5} and reduce to their scalar counterparts in Eq.~\eqref{41} when every eigenspace has dimension one. Moreover, as discussed in Appendix~\ref{app:A}, the same three-term structure also arises in the higher-order adiabatic approximation method for closed quantum systems~\cite{PhysRevA.78.052508,PhysRevLett.104.170406}. 

Substituting Eqs.~\eqref{47} and~\eqref{49} into Eq.~\eqref{25}, and using $\dot w_\beta(s,0)=-A_{\beta\beta}(s)w_\beta(s,0)$, we find the second-order off-diagonal coefficient matrices as
\begin{equation}
\begin{aligned}
R_{\alpha\beta}^{(2)}(s)
={}&
\frac{1}{\Delta_{\alpha\beta}(s)}
\Biggl\{
\frac{\mathrm d}{\mathrm ds}
\left[
\frac{A_{\alpha\beta}(s)}{\Delta_{\alpha\beta}(s)}
\right]
+\frac{
A_{\alpha\alpha}(s)A_{\alpha\beta}(s)
-A_{\alpha\beta}(s)A_{\beta\beta}(s)
}{
\Delta_{\alpha\beta}(s)
}
+\sum_{\gamma=0,\gamma\ne\alpha,\beta}^{N-1}
\frac{A_{\alpha\gamma}(s)A_{\gamma\beta}(s)}
{\Delta_{\gamma\beta}(s)}
\Biggr\}\\
&w_\beta(s,0)R_\beta(0)w_\beta^{-1}(s,0)
+\frac{A_{\alpha\beta}(s)}{\Delta_{\alpha\beta}(s)}
R_{\beta\beta}^{(1)}(s),
\end{aligned}
\label{51}
\end{equation}
where $R_{\beta\beta}^{(1)}(s)$ is given by Eq.~\eqref{49}. Eqs.~\eqref{29} and~\eqref{32} then yield the second-order diagonal coefficient matrices
\begin{equation}
R_{\alpha\alpha}^{(2)}(s)
=w_\alpha(s,0)\Biggl[
-\sum_{\beta=0,\beta\ne\alpha}^{N-1}R_{\alpha\beta}^{(2)}(0)\\
-\sum_{\beta=0,\beta\ne\alpha}^{N-1}\int_0^s
w_\alpha^{-1}(\xi,0)A_{\alpha\beta}(\xi)
R_{\beta\alpha}^{(2)}(\xi)w_\alpha(\xi,0)\,\mathrm d\xi
\Biggr]w_\alpha^{-1}(s,0),
\label{52}
\end{equation}
where $R_{\alpha\beta}^{(2)}(0)$ is obtained by evaluating Eq.~\eqref{51} at $s=0$. Together with Eq.~\eqref{21}, Eqs.~\eqref{51} and~\eqref{52} determine the second-order correction.

\section{Comparison with exact numerical simulations}\label{sec:7}

To validate the effectiveness and reliability of our proposed QAPT, in this section, we apply it to the Landau-Zener Hamiltonian with a bit-phase-flip noise (Example I). This model is particularly suitable because its simple Bloch equations can be solved numerically by the well-developed Runge-Kutta method. Thus, it provides a good benchmark for assessing the accuracy of our proposed QAPT at different truncation orders.

The Landau-Zener Hamiltonian reads $\hat{H}_{\mathrm{LZ}}(t)=\frac{1}{2}[\omega_0\hat{\sigma}_z+\Delta(t)\hat{\sigma}_x]$, where $\omega_0>0$ is the time-independent detuning frequency of the two-level system and $\Delta(t)$ is the time-dependent sweep parameter. Following Ref.~\cite{PhysRevA.102.052215}, we assume the two-level system experiences a bit-phase-flip noise. The decoherence dynamics of the system is described by the following Lindblad master equation
\begin{equation}\label{53}
\frac{\mathrm{d}}{\mathrm{d}t}\rho(t)=-\mathrm{i}[\hat{H}_{\mathrm{LZ}}(t),\rho(t)]+\Gamma[\hat{\sigma}_{y}\rho(t)\hat{\sigma}_{y}-\rho(t)],
\end{equation}
where $\Gamma>0$ denotes the decay rate. The corresponding Liouvillian superoperator $\mathbb{L}(s)$ is given by
\begin{equation}\label{54}
\mathbb{L}(s)=\left[
                \begin{array}{cccc}
                 0 & 0 & 0 & 0\\
0 & -2\Gamma & -\omega_0 & 0\\
0 & \omega_0 & 0 & -\omega_{0}\tan\theta(s)\\
0 & 0 & \omega_{0}\tan\theta(s) & -2\Gamma
                \end{array}
              \right],
\end{equation}
where $\theta(s)=\arctan[\Delta(s)/\omega_{0}]$. One easily finds that $\mathbb{L}(s)$ has four instantaneous eigenvalues:
$\lambda_0(s)=0$, $\lambda_1(s)=-2\Gamma$, $\lambda_2(s)=-\Gamma-\kappa(s)$ and $\lambda_3(s)=-\Gamma+\kappa(s)$ with $\kappa(s)\equiv\sqrt{\Gamma^2-\varpi^2(s)}$ and $\varpi(s)\equiv\sqrt{\omega_0^2+\Delta^2(s)}$. The four right generalized eigenvectors are
\begin{equation}
\begin{aligned}
|\mathcal{D}_0(s)\rangle\rangle &=
\begin{bmatrix}1&0&0&0\end{bmatrix}^{\mathrm{T}},\quad&
|\mathcal{D}_1(s)\rangle\rangle &=
\begin{bmatrix}0&\sin\theta(s)&0&\cos\theta(s)\end{bmatrix}^{\mathrm{T}},\\
|\mathcal{D}_2(s)\rangle\rangle &=
\begin{bmatrix}0&-\cos\theta(s)&\dfrac{\Gamma-\kappa(s)}{\varpi(s)}&\sin\theta(s)\end{bmatrix}^{\mathrm{T}},\quad&
|\mathcal{D}_3(s)\rangle\rangle &=
\begin{bmatrix}0&-\cos\theta(s)&\dfrac{\Gamma+\kappa(s)}{\varpi(s)}&\sin\theta(s)\end{bmatrix}^{\mathrm{T}},
\end{aligned}
\label{55}
\end{equation}
and the corresponding left generalized eigenvectors are
\begin{equation}
\begin{aligned}
\langle\langle \mathcal{E}_0(s)| &=
\begin{bmatrix}
1&0&0&0
\end{bmatrix},\quad
\langle\langle \mathcal{E}_1(s)| =
\begin{bmatrix}
0&\sin\theta(s)&0&\cos\theta(s)
\end{bmatrix},\\
\langle\langle \mathcal{E}_2(s)| &=
\begin{bmatrix}
0 & -\dfrac{\cos\theta(s)[\Gamma+\kappa(s)]}{2\kappa(s)} & -\dfrac{\varpi(s)}{2\kappa(s)} & \dfrac{\sin\theta(s)[\Gamma+\kappa(s)]}{2\kappa(s)}
\end{bmatrix},\\
\langle\langle \mathcal{E}_3(s)| &=
\begin{bmatrix}
0 & \dfrac{\cos\theta(s)[\Gamma-\kappa(s)]}{2\kappa(s)} & \dfrac{\varpi(s)}{2\kappa(s)} & \dfrac{\sin\theta(s)[\kappa(s)-\Gamma]}{2\kappa(s)}
\end{bmatrix}.
\end{aligned}
\label{56}
\end{equation}
In this section, we choose the driving protocol such that $\varpi(s)>\Gamma$ throughout the interval $s\in[0,1]$. Under this driving protocol, $\kappa(s)$ is nonzero and remains purely imaginary, keeping the four eigenvalues distinct throughout, so the non-degenerate QAPT, displayed in Sec.~\ref{sec:5}, applies here.

We choose a linear driving protocol $\Delta(s)=\Delta_f s$ and assume the initial state is $\rho(0)=|1\rangle\langle 1|$. In the superoperator formalism, this chosen initial state is represented by $|\rho(0)\rangle\rangle=|\mathcal{D}_0(0)\rangle\rangle-|\mathcal{D}_1(0)\rangle\rangle$. Then, using Eq.~\eqref{20}, we find the zeroth-order adiabatic solution is
\begin{equation}\label{57}
|\rho^{(0)}(s)\rangle\rangle
=|\mathcal{D}_0(s)\rangle\rangle-U_{1}^{(0)}(s,0)|\mathcal{D}_1(s)\rangle\rangle,
\end{equation}
where $U_1^{(0)}(s,0)=\exp(-2\Gamma s/v)$ and the first-order correction predicted by Eq.~\eqref{41} is
\begin{equation}\label{58}
\begin{aligned}
|\rho^{(1)}(s)\rangle\rangle
={}&
\left[-U_{1}^{(0)}(s,0) C_2(s)+U_{2}^{(0)}(s,0) C_2(0)\right]|\mathcal{D}_2(s)\rangle\rangle \\
&+\left[-U_{1}^{(0)}(s,0) C_3(s)+U_{3}^{(0)}(s,0) C_3(0)\right]|\mathcal{D}_3(s)\rangle\rangle \\
&+U_{1}^{(0)}(s,0)\left[\mathcal{J}_{21}(s)+\mathcal{J}_{31}(s)\right]|\mathcal{D}_1(s)\rangle\rangle ,
\end{aligned}
\end{equation}
where $U_2^{(0)}(s,0)=\sqrt{\kappa(0)[\Gamma+\kappa(s)]/\{\kappa(s)[\Gamma+\kappa(0)]\}
}\exp\left[\int_0^s\lambda_2(s')\,\mathrm{d}s'/v\right]$, $U_3^{(0)}(s,0)=[U_2^{(0)}(s,0)]^*$, $C_2(s)=-\dot{\theta}(s)[\Gamma+\kappa(s)]/\{2\kappa(s)[\Gamma-\kappa(s)]\}$, $C_3(s)=\dot{\theta}(s)[\Gamma-\kappa(s)]/\{2\kappa(s)[\Gamma+\kappa(s)]\}$ and $\mathcal{J}_{l1}(s)=\int_0^s C_l(s')\allowbreak\dot{\theta}(s')\,\mathrm{d}s'$ with $l=2,3$. 

\begin{figure}[!htbp]
\centering
\includegraphics[width=\linewidth]{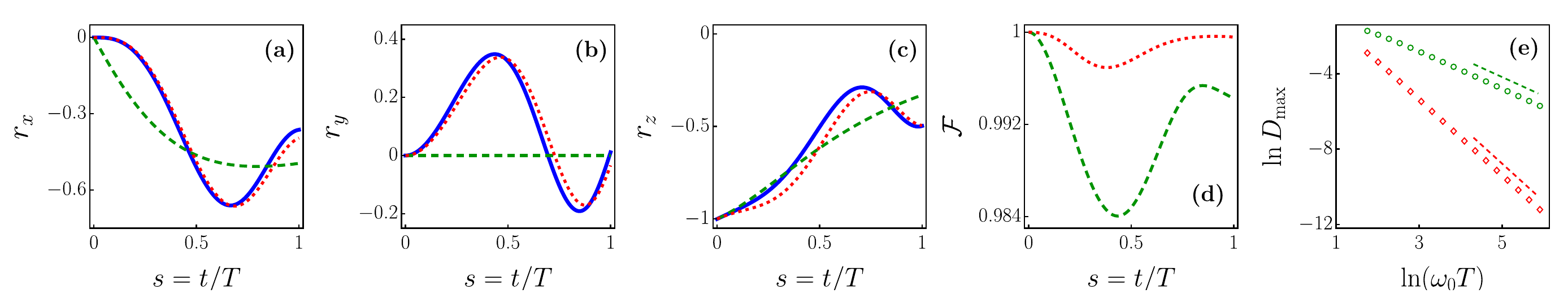}
\caption{The Bloch components (a) $r_x(s)$, (b) $r_y(s)$, and (c) $r_z(s)$ are plotted as a function of $s$. The blue solid curves in (a)-(c) denote the exact numerical solution. The green long-dashed and red short-dashed curves in (a)-(d) denote the zeroth- and first-order QAPT, respectively. (d) Uhlmann fidelity $\mathcal{F}[\rho^{[n]}(s),\rho(s)]$ for $n=0,1$ versus $s$. (e) Maximum trace distance $D_{\max}^{[n]}(T)$ over $0\leqslant s\leqslant1$ versus $\omega_0 T$ in natural-logarithmic coordinates. Green open circles and red open diamonds denote the zeroth- and first-order QAPT, respectively. The dashed lines indicate the $T^{-1}$ and $T^{-2}$ scaling laws. The fitted slopes are $-0.9992$ and $-2.0011$ for the zeroth- and first-order QAPT, respectively. Parameters are chosen as $\Gamma/\omega_0=0.045$ and $\Delta_f/\omega_0=1.5$.}
\label{fig:lz-numerics}
\end{figure}

In Fig.~\ref{fig:lz-numerics}, we compare the numerical result obtained from a direct Runge-Kutta solution of Eq.~\eqref{53} with the result of our proposed QAPT. For the chosen initial state, the zeroth-order adiabatic solution yields $r_y(s)=0$ for $s\in[0,1]$, where $r_{x,y,z}(t)\equiv\text{Tr}[\rho(t)\hat{\sigma}_{x,y,z}]$ are the components of the Bloch vector. Such a vanishing is an artifact of the zeroth-order approximation rather than a physical constraint. Our first-order correction removes this artificial restriction by taking the off-diagonal Berry-connection blocks into account, which couple the two initially populated eigenspaces to the other two eigenspaces. As a result, it generates a nonzero $r_y(s)$, which is in good agreement with the exact numerical simulations.

To assess how accurately our proposed QAPT describes the dissipative dynamics, we compare its predictions with the exact numerical solution by using the following Uhlmann fidelity~\cite{Uhlmann1976}
\begin{equation}
\mathcal{F}(\rho,\varrho)
\equiv \operatorname{Tr}\bigg{(}
\sqrt{\sqrt{\rho}\,\varrho\sqrt{\rho}}
\bigg{)}
\label{59}
\end{equation}
as the measure of accuracy. When $\rho=\varrho$, one has $\mathcal{F}(\rho,\varrho)=1$. We compute the Uhlmann fidelity between $\rho^{[n]}(s)$, which is the density matrix corresponding to $|\rho^{[n]}(s)\rangle\rangle$, and the exact numerical solution $\rho(s)$. As displayed in Fig.~\ref{fig:lz-numerics}(d), $\mathcal{F}[\rho^{[1]}(s),\rho(s)]$ remains very close to 1, whereas $\mathcal{F}[\rho^{[0]}(s),\rho(s)]$ shows a visible deviation from 1. This again demonstrates the superiority of our QAPT compared with the traditional adiabatic approximation. To verify our QAPT converges in the large-$T$ regime, we examine how the error of the truncated approximation scales with the small parameter $v=1/T$. In particular, we check whether the error decreases at the expected power-law rate as $T$ increases. To this aim, we examine the error scaling in Fig.~\ref{fig:lz-numerics}(e) by using the maximum trace distance~\cite{Wilde2017}, namely,
\begin{equation}
D_{\max}^{[n]}(T)
\equiv \max_{s\in[0,1]}
\left\{
\frac{1}{2}\operatorname{Tr}
\sqrt{
[\rho(s)-\rho^{[n]}(s)]^{\dagger}
[\rho(s)-\rho^{[n]}(s)]
}
\right\}
\label{60}
\end{equation}
over the whole driving protocol. As shown in Fig.~\ref{fig:lz-numerics}(e), $D_{\max}^{[n]}(T)$ decreases monotonically with $\omega_0T$ for different truncations. One sees that the first-order error $D_{\max}^{[1]}(T)$ is smaller than the zeroth-order error $D_{\max}^{[0]}(T)$ over the entire range of durations considered. Moreover, we find $D_{\max}^{[n]}(T)$ precisely proportional to $T^{-1}$ and $T^{-2}$ for $n=0,1$, respectively. This result confirms that our proposed QAPT provides a controlled systematic asymptotic expansion in the small parameter $v=1/T$, whose truncation error scales as $T^{-(n+1)}$ when the expansion is truncated at order $n$. 

In the above example, we successfully demonstrated the effectiveness of our proposed non-degenerate QAPT. In Appendix~\ref{app:C}, we present an additional example (Example III) to demonstrate that the degenerate QAPT displayed in Sec.~\ref{sec:6} also performs satisfactorily.

\section{Comparison with the SDPT method}\label{sec:8}

\subsection{Reproduction of SDPT}\label{subsec:8A}

The SDPT describes the dissipative dynamics of an open quantum system through a series of perturbative corrections to the instantaneous steady state~\cite{PhysRevLett.119.050601}. This method is based on the assumption that there exists a unique instantaneous steady state $|\pi(t)\rangle\rangle$ satisfying $\mathbb L(t)|\pi(t)\rangle\rangle=0$ and that the nonstationary eigenvalues are uniformly bounded away from zero in their real parts~\cite{PhysRevLett.119.050601}. This means that, over a sufficiently long relaxation time, the instantaneous steady state $|\pi(t)\rangle\rangle$ provides the leading-order contribution, while all the nonstationary modes can be treated as perturbative corrections. Within the superoperator formalism, the SDPT prediction can be written as~\cite{PhysRevLett.119.050601}
\begin{equation}
|\rho_{\mathrm{slow}}(t)\rangle\rangle\simeq
\left[
\mathds{1}_{D^2}
-\mathbb L^{\mathrm D}(t)\frac{\mathrm d}{\mathrm dt}
\right]^{-1}
|\pi(t)\rangle\rangle,
\label{61}
\end{equation}
where $\mathbb L^{\mathrm D}(t)$ denotes the Drazin inverse of $\mathbb L(t)$~\cite{Drazin1958}. From the above expression, one sees that $|\rho_{\mathrm{slow}}(t)\rangle\rangle$ is fully determined by $\mathbb L(t)$ and is independent of the prescribed initial state. Due to this deficiency, the SDPT fails to accurately capture the early-time dynamical details~\cite{PhysRevLett.119.050601}. In what follows, we shall demonstrate that our proposed QAPT reduces to the SDPT once the transient dynamical information at early times is discarded.

To this aim, we label the stationary eigenvalue of $\mathbb L(s)$ by $\lambda_0(s)=0$ and the corresponding right generalized eigenvector by $|\mathcal D_0(s)\rangle\rangle=|\pi(s)\rangle\rangle$. Following Ref.~\cite{PhysRevLett.119.050601}, we assume $\operatorname{Re}[\lambda_\beta(s)]<0$ for $\beta\ne0$, which means their contributions decay exponentially. Then, using the recursion relation in Eq.~\eqref{35}, we have $r_{0\beta}^{(p)}=0$ for $p\geqslant 1$. At the same time, Eq.~\eqref{36} and the initial-state conditions of Eqs.~\eqref{33} and~\eqref{34} yield $r_{00}^{(p)}=\delta_{p0}$. Using these expressions and retaining only the terms with $\beta=0$, we can express the $p$th-order SDPT correction as
\begin{equation}
|\rho_{\text{slow}}^{(p)}(s)\rangle\rangle
=\sum_{\alpha=0}^{N-1}
r_{\alpha0}^{(p)}(s)|\mathcal D_\alpha(s)\rangle\rangle,
\label{62}
\end{equation}
from which one sees $|\rho_{\text{slow}}^{(0)}(s)\rangle\rangle=|\pi(s)\rangle\rangle$. Setting $\beta=0$ in Eq.~\eqref{35}, we have
\begin{equation}\label{63}
\lambda_\alpha(s)r_{\alpha0}^{(p+1)}(s)
=\dot r_{\alpha0}^{(p)}(s)
+\sum_{\gamma=0}^{N-1}\Omega_{\alpha\gamma}(s)r_{\gamma0}^{(p)}(s).
\end{equation}
On the other hand, by differentiating Eq.~\eqref{62} with respect to $s$, projecting the result onto $\langle\langle\mathcal E_\alpha(s)|$ on both sides and using the biorthonormality relation $\langle\langle \mathcal{E}_{\alpha}(s)|D_{\gamma}(s)\rangle\rangle=\delta_{\alpha\gamma}$, we obtain
\begin{equation}
\langle\langle\mathcal E_\alpha(s)|\dot\rho_{\text{slow}}^{(p)}(s)\rangle\rangle=\dot r_{\alpha0}^{(p)}(s)
+\sum_{\gamma=0}^{N-1}\Omega_{\alpha\gamma}(s)r_{\gamma0}^{(p)}(s),
\label{64}
\end{equation}
from which we can determine the $(p+1)$th-order slow-driving coefficient as
\begin{equation}\label{65}
r_{\alpha0}^{(p+1)}(s)=\frac{1}{\lambda_\alpha(s)}\langle\langle\mathcal E_\alpha(s)|\dot\rho_{\text{slow}}^{(p)}(s)\rangle\rangle.
\end{equation}
Multiplying Eq.~\eqref{65} by $|\mathcal{D}_\alpha(s)\rangle\rangle$ and summing over $\alpha$ from $1$ to $N-1$, we can rewrite the scalar recursion relation in the following operator form
\begin{equation}
\begin{aligned}
|\rho_{\text{slow}}^{(p+1)}(s)\rangle\rangle
&=
\left[
\sum_{\alpha=1}^{N-1}
\frac{|\mathcal D_\alpha(s)\rangle\rangle
\langle\langle\mathcal E_\alpha(s)|}{\lambda_\alpha(s)}
\right]
|\dot\rho^{(p)}_{\text{slow}}(s)\rangle\rangle\\
&=\mathbb L^{\mathrm D}(s)|\dot\rho_{\text{slow}}^{(p)}(s)\rangle\rangle.
\end{aligned}
\label{66}
\end{equation}
The sum in Eq.~\eqref{66} acts as the inverse of $\mathbb L(s)$ on the subspace of traceless operators, and it annihilates the instantaneous steady state. This can equivalently be characterized by the identities $\mathbb L(s)\mathbb L^{\mathrm D}(s)=\mathbb L^{\mathrm D}(s)\mathbb L(s)=\mathds{1}_{D^2}-\mathbb P_0(s)$ and $\mathbb L^{\mathrm D}(s)|\pi(s)\rangle\rangle=0$ with $\mathbb P_0(s)\equiv|\pi(s)\rangle\rangle\langle\langle\mathcal E_0(s)|$. These are precisely the defining relations of the Drazin inverse, so the sum in Eq.~\eqref{66} is identified as $\mathbb L^{\mathrm D}(s)$. With this identification, Eq.~\eqref{66} expresses the $(p+1)$th-order correction in terms of the time derivative of the $p$th-order correction. Starting from $p=0$ with $|\rho_{\text{slow}}^{(0)}(s)\rangle\rangle=|\pi(s)\rangle\rangle$, one can repeatedly apply Eq.~\eqref{66} to generate the higher-order corrections as $|\rho_{\text{slow}}^{(p)}(s)\rangle\rangle=[\mathbb L^{\mathrm D}(s)\text{d}/\text{d}s]^{p}|\pi(s)\rangle\rangle$. Then, summing over $p$ with the factor $v^{p}$, we finally arrive at
\begin{equation}
|\rho_{\text{slow}}(s)\rangle\rangle=\sum_{p=0}^{\infty}v^{p}|\rho^{(p)}_{\mathrm{slow}}(s)\rangle\rangle=\sum_{p=0}^{\infty}\bigg{[}v\mathbb L^{\mathrm D}(s)\frac{\mathrm d}{\mathrm ds}\bigg{]}^{p}|\pi(s)\rangle\rangle=\left[
\mathds{1}_{D^2}
-v\mathbb L^{\mathrm D}(s)\frac{\mathrm d}{\mathrm ds}
\right]^{-1}
|\pi(s)\rangle\rangle,
\label{67}
\end{equation}
which reproduces Eq.~\eqref{61} when the rescaled time $s$ is replaced by the physical time $t$.

The difference between QAPT and SDPT can now be stated explicitly. According to Eq.~\eqref{37}, the state vector can be separated into $|\rho(s)\rangle\rangle=|\rho_{\mathrm{slow}}(s)\rangle\rangle+|\rho_{\mathrm{tr}}(s)\rangle\rangle$. Here, the first term $|\rho_{\mathrm{slow}}(s)\rangle\rangle$ is precisely the contribution predicted by the SDPT, and the second term
\begin{equation}
|\rho_{\mathrm{tr}}(s)\rangle\rangle
=
\sum_{p=0}^{\infty}\sum_{\beta=1}^{N-1}\sum_{\alpha=0}^{N-1}
v^p U_\beta^{(0)}(s,0) r_{\alpha\beta}^{(p)}(s)
|\mathcal D_\alpha(s)\rangle\rangle,
\label{68}
\end{equation}
which originates from the nonstationary eigenspaces, represents the transient behavior. If only the slow-driving part $|\rho_{\mathrm{slow}}(s)\rangle\rangle$ is retained, the prescribed initial-state condition cannot be satisfied, because $|\rho_{\mathrm{slow}}(0)\rangle\rangle$ is built from the instantaneous steady state at $s=0$, rather than from the actual initial state. No such problem exists in our proposed QAPT: the initial conditions of Eqs.~\eqref{33} and~\eqref{34} ensure that this transient part compensates the slow-driving part at $s=0$. Thus, our proposed method satisfies $|\rho^{[n]}(0)\rangle\rangle=|\rho(0)\rangle\rangle$ at every truncation order, even when the initial state is the instantaneous steady state. The transient term of $|\rho_{\mathrm{tr}}(s)\rangle\rangle$ supplies the necessary correction at early times and subsequently decays, leaving the slow-driving part $|\rho_{\mathrm{slow}}(s)\rangle\rangle$ as the long-time asymptotic solution. This is why QAPT correctly describes the dynamics over the entire regime $t\in[0,T]$, including the early-time regime where SDPT exhibits substantial error due to the unmatched initial-state condition. This error of SDPT cannot be resolved by merely increasing the order of the slow-driving series. In this sense, our proposed QAPT is more general than the SDPT: the slow-driving result is only the post-transient or long-time asymptote of our method. The following example (Example II) compares both methods with the exact numerical solution, focusing on the initial relaxation and on the accuracy over the full evolution interval.

\subsection{Example II}\label{subsec:8B}

In this subsection, we use one example to provide a quantitative comparison of the two different methods. We consider a two-level system coupled to a thermal environment. The corresponding Lindblad master equation reads~\cite{PhysRevLett.119.050601}
\begin{equation}
\frac{\mathrm{d}\rho(t)}{\mathrm{d}t}
=-\mathrm{i}\left[\frac{\Delta(t)}{2}\hat\sigma_x,\rho(t)\right]
+\Gamma(\bar n+1)\mathfrak D[\hat\sigma_-]\rho(t)
+\Gamma\bar n\mathfrak D[\hat\sigma_+]\rho(t),
\label{69}
\end{equation}
where $\mathfrak D[\hat{\sigma}_i]\rho\equiv\hat{\sigma}_i\rho\hat{\sigma}_i^\dagger-\{\hat{\sigma}_i^\dagger\hat{\sigma}_i,\rho\}/2$, and $\bar{n} = [\exp(\varsigma \omega)-1]^{-1}$ is the mean occupation number with $\varsigma$ being the inverse temperature. The associated Liouvillian superoperator is
\begin{equation}
\mathbb L(s)=
\begin{bmatrix}
0&0&0&0\\
0&-\Gamma_\varsigma/2&0&0\\
0&0&-\Gamma_\varsigma/2&-\Delta(s)\\
-\Gamma&0&\Delta(s)&-\Gamma_\varsigma
\end{bmatrix},
\label{70}
\end{equation}
with $\Gamma_\varsigma\equiv\Gamma(2\bar n+1)$. The four instantaneous eigenvalues of $\mathbb L(s)$ are $\lambda_0=0$, $\lambda_x=-\Gamma_\varsigma/2$ and $\lambda_\pm(s)=-3\Gamma_\varsigma/4\pm\bar{\kappa}(s)$ with
$\bar{\kappa}(s)=\sqrt{\Gamma_\varsigma^2/16-\Delta(s)^2}$. The right generalized eigenvectors are given by
\begin{equation}
\begin{aligned}
|\mathcal{D}_0(s)\rangle\rangle&=
\begin{bmatrix}1&0&\mathcal Y(s)&\mathcal Z(s)\end{bmatrix}^{\mathrm T},
&|\mathcal{D}_x(s)\rangle\rangle&=\begin{bmatrix}0&1&0&0\end{bmatrix}^{\mathrm T},\\
|\mathcal{D}_+(s)\rangle\rangle&=
\begin{bmatrix}0&0&1&\mathcal X(s)\end{bmatrix}^{\mathrm T},
&|\mathcal{D}_-(s)\rangle\rangle&=
\begin{bmatrix}0&0&\mathcal X(s)&1\end{bmatrix}^{\mathrm T},
\end{aligned}
\label{71}
\end{equation}
where $\mathcal Y(s)=2\Gamma\Delta(s)/[\Gamma_\varsigma^2+2\Delta^2(s)]$, $\mathcal Z(s)=-\Gamma\Gamma_\varsigma/[\Gamma_\varsigma^2+2\Delta^2(s)]$ and $\mathcal X(s)=\Delta(s)/[\Gamma_\varsigma/4+\bar{\kappa}(s)]$, and the corresponding left generalized eigenvectors are
\begin{equation}
\begin{aligned}
\langle\langle \mathcal{E}_0(s)|&=\begin{bmatrix}1&0&0&0\end{bmatrix},
\qquad \langle\langle \mathcal{E}_x(s)|=\begin{bmatrix}0&1&0&0\end{bmatrix},\\
\langle\langle \mathcal{E}_+(s)|&=\frac{1}{1-\mathcal X(s)^2}
\begin{bmatrix}\mathcal X(s)\mathcal Z(s)-\mathcal Y(s)&0&1&-\mathcal X(s)\end{bmatrix},\\
\langle\langle \mathcal{E}_-(s)|&=\frac{1}{1-\mathcal X(s)^2}
\begin{bmatrix}\mathcal X(s)\mathcal Y(s)-\mathcal Z(s)&0&-\mathcal X(s)&1\end{bmatrix}.
\end{aligned}
\label{72}
\end{equation}

In this subsection, we choose the driving protocol $\Delta(s)=\Delta_0\cos(\pi s)$ with
$0<\Delta_0<\Gamma_\varsigma/4$, and assume the initial state is a maximally mixed state $|\rho(0)\rangle\rangle=\begin{bmatrix}1&0&0&0\end{bmatrix}^{\mathrm T}$. We find the zeroth-order solution is
\begin{equation}
|\rho^{(0)}(s)\rangle\rangle
=|\mathcal{D}_0(s)\rangle\rangle
+U_+^{(0)}(s,0)r_+(0)|\mathcal{D}_+(s)\rangle\rangle
+U_-^{(0)}(s,0)r_-(0)|\mathcal{D}_-(s)\rangle\rangle,
\label{73}
\end{equation}
where the initial coefficients are given by $r_x(0)=0$, $r_+(0)=[\mathcal X(0)\mathcal Z(0)-\mathcal Y(0)]/[1-\mathcal X(0)^2]$, $r_-(0)=[\mathcal X(0)\mathcal Y(0)-\mathcal Z(0)]/[1-\mathcal X(0)^2]$, and $U_{\pm}^{(0)}(s,0)=\sqrt{\left(1-\mathcal{X}(0)^2\right)/\left(1-\mathcal{X}(s)^2\right)}\exp\left[\int_0^s\lambda_{\pm}(\xi)\,\mathrm{d}\xi/v\right]$. The first-order correction is
\begin{equation}
\begin{split}
|\rho^{(1)}(s)\rangle\rangle
={}&\Bigg\{
\frac{\dot{\mathcal Y}(s)-\mathcal X(s)\dot{\mathcal Z}(s)}
{[1-\mathcal X(s)^2]\lambda_+(s)}
+U_-^{(0)}(s,0)Q(s)r_-(0)
+U_+^{(0)}(s,0)\mathcal J(s)r_+(0)
\Bigg\}|\mathcal{D}_+(s)\rangle\rangle\\
&+\Bigg\{
\frac{\dot{\mathcal Z}(s)-\mathcal X(s)\dot{\mathcal Y}(s)}
{[1-\mathcal X(s)^2]\lambda_-(s)}
-U_+^{(0)}(s,0)Q(s)r_+(0)
-U_-^{(0)}(s,0)\mathcal J(s)r_-(0)
\Bigg\}|\mathcal{D}_-(s)\rangle\rangle,
\end{split}
\label{74}
\end{equation}
where $Q(s)=\Gamma_\varsigma\dot\Delta(s)/[16\bar{\kappa}^3(s)]$ and $\mathcal J(s)=\int_0^s\Gamma_\varsigma^2\dot\Delta^2(\xi)/[128\bar{\kappa}^5(\xi)]\mathrm{d}\xi$.
The second-order correction is
\begin{equation}
\begin{aligned}
|\rho^{(2)}(s)\rangle\rangle
={}&\big\{b_+(s)+U_+^{(0)}(s,0)[H(s) r_+(0)-b_+(0)]
       +[U_-^{(0)}(s,0)K(s)-U_+^{(0)}(s,0)K(0)]r_-(0)\big\}|\mathcal D_+(s)\rangle\rangle\\
 &+\big\{b_-(s)+U_-^{(0)}(s,0)[H(s) r_-(0)-b_-(0)]
       +[U_+^{(0)}(s,0)K(s)-U_-^{(0)}(s,0)K(0)]r_+(0)\big\}|\mathcal D_-(s)\rangle\rangle,
\end{aligned}
\label{75}
\end{equation}
where $H(s)=(\mathcal J(s)^2-Q(s)^2)/2$, $K(s)=\dot Q(s)/[2\bar\kappa(s)]-Q(s)\mathcal J(s)$, $b_+(s)=[B_y(s)-\mathcal X(s)B_z(s)]/\{\Gamma[1-\mathcal X(s)^2]\lambda_+(s)\}$ and $b_-(s)=[B_z(s)-\mathcal X(s)B_y(s)]/\{\Gamma[1-\mathcal X(s)^2]\lambda_-(s)\}$, with $B_y(s)=2\mathcal Z(s)\ddot{\mathcal Y}(s)+\mathcal Y(s)\ddot{\mathcal Z}(s)+3\dot{\mathcal Y}(s)\dot{\mathcal Z}(s)$ and $B_z(s)=\mathcal Z(s)\ddot{\mathcal Z}(s)-\mathcal Y(s)\ddot{\mathcal Y}(s)+\dot{\mathcal Z}(s)^{\,2}-\dot{\mathcal Y}(s)^{\,2}$.

\begin{figure}[!htbp]
\centering
\includegraphics[width=0.95\linewidth]{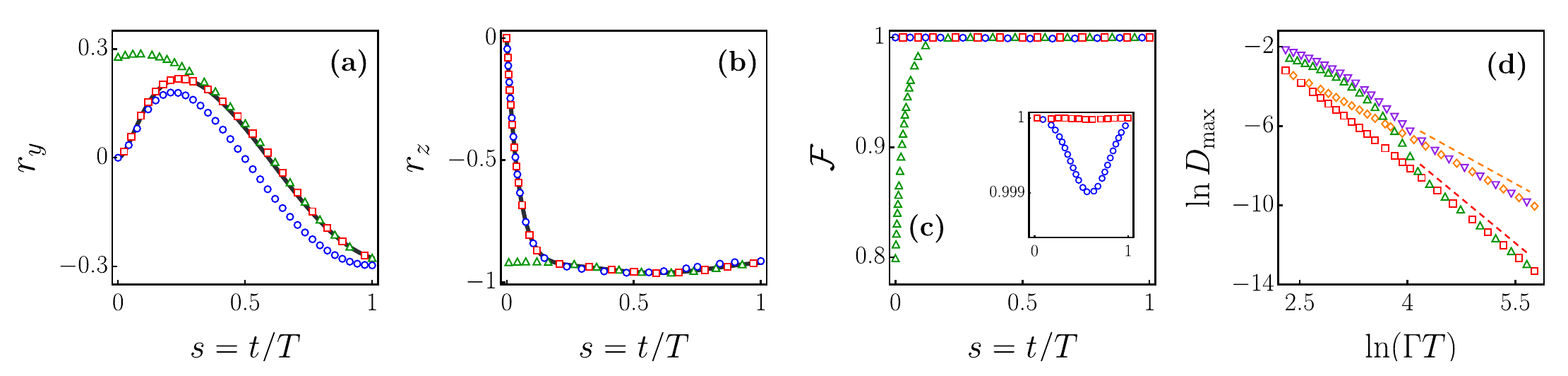}
\caption{The Bloch components (a) $r_{y}(s)$ and (b) $r_z(s)$, together with (c) the Uhlmann fidelity, are plotted as functions of $s$. In (a)-(c), we use $\Gamma T=20$. The black solid curves in (a) and (b) are exact numerical simulations. The blue circles, red squares and green triangles denote the zeroth-order QAPT, the second-order QAPT and the second-order SDPT results, respectively. (d) Maximum trace distance from the exact solution over $0.2\leqslant s\leqslant1$ versus $\Gamma T$ in natural-logarithmic coordinates. Orange diamonds and purple inverted triangles denote the first-order QAPT and SDPT, respectively. Red squares and green triangles denote their second-order counterparts. The dashed lines indicate $T^{-2}$ and $T^{-3}$ scaling laws. The fitted slopes are $-2.0013$ and $-2.0085$ for the first-order QAPT and SDPT, respectively, and $-2.9913$ for both the second-order results. Other parameters are chosen as $\bar n=0.02$, $\omega/\Gamma=100$, $\Delta_0/\Gamma=0.169$.}
\label{fig:bath-numerics}
\end{figure}

Figures~\ref{fig:bath-numerics}(a) and~(b) compare the Bloch components $r_{y,z}(s)$ predicted by our proposed QAPT and the SDPT with those from the exact numerical simulation. One sees that the second-order QAPT results agree well with the exact numerical solution, as expected. However, the second-order SDPT cannot correctly describe the early-time dynamics. It yields accurate results only at sufficiently large $s$. Figure~\ref{fig:bath-numerics}(c) displays the Uhlmann fidelity between the state predicted by the two analytical methods and the exact numerical state. Clearly, our proposed QAPT predictions are much closer to the exact numerical solution than those of the SDPT. To examine how the approximation errors scale with the total evolution time $T$, in Fig.~\ref{fig:bath-numerics}(d), we compare the first- and second-order approximations obtained from QAPT and SDPT with the exact numerical solution by using the maximum trace distance of Eq.~\eqref{60}. The QAPT errors closely follow the expected power laws, whereas the SDPT errors exhibit noticeable deviations in the small-$s$ regimes, owing to the neglected initial transient contributions. As $T$ increases, these transient contributions become negligible, and the SDPT error curves approach their QAPT counterparts, recovering the same asymptotic scaling. Moreover, we confirm the first- and second-order errors scale as $T^{-2}$ and $T^{-3}$ in the large-$T$ regime, respectively, consistent with the expected error scaling $D_{\max}^{[n]}(T) \propto T^{-(n+1)}$.

\section{Applications in finite-time thermodynamic processes}\label{sec:9}

We now apply the QAPT to compute the irreversible quantum work (IQW)~\cite{PhysRevLett.107.140404,PhysRevLett.113.260601,Onishchenko2024} during finite-time thermodynamic processes governed by the dissipative dynamics of a driven quantum system coupled to a thermal bath. In these processes, the thermal bath is at a fixed inverse temperature $\varsigma=T_b^{-1}$, while the driven system may deviate from its instantaneous thermal equilibrium due to the dissipation. The process is therefore non-quasistatic and gives rise to IQW, which quantitatively describes the irreversibility of finite-time thermodynamic processes. Let us consider a quantum system whose Hamiltonian $\hat H(\boldsymbol\Lambda)$ is controlled by a smooth driving protocol involving $M$ parameters $\boldsymbol\Lambda=(\Lambda_1,\Lambda_2,\ldots,\Lambda_M)$. We assume the dissipative dynamics of the quantum system is determined by a Lindblad master equation specified by Eqs.~\eqref{1} and~\eqref{2}, in which $\mathbb{L}(s)$ has a non-degenerate spectrum with a unique instantaneous steady state $\pi_{\boldsymbol\Lambda}=\mathrm e^{-\varsigma\hat H(\boldsymbol\Lambda)}/\operatorname{Tr}[\mathrm e^{-\varsigma\hat H(\boldsymbol\Lambda)}]$. Throughout this section, we assume that the system is
initially prepared in its instantaneous thermal equilibrium state.

Following Refs.~\cite{PhysRevE.76.031105,Alicki_1979,Rezek_2006}, we define the quantum work done on the system as $\mathrm dW=\operatorname{Tr}[\rho(t)\partial_t\hat H(t)]\mathrm dt$. Within the superoperator formalism, the mean quantum work during the time interval $t\in[0,T]$ is then given by~\cite{Hu2020}
\begin{equation}
W=\frac1D\int_0^T\langle\langle\partial_t h(t)|\rho(t)\rangle\rangle\,\mathrm dt,
\label{76}
\end{equation}
where $\langle\langle h(t)|=[h_0(t),h_1(t),\ldots,h_{D^2-1}(t)]$ with components $h_n(t)=\operatorname{Tr}[\hat H(t)\hat\sigma_n]$. The total and quasistatic powers are then given by $P(t)=D^{-1}\langle\langle\partial_t h(t)|\rho(t)\rangle\rangle$ and $P^{(0)}(t)=D^{-1}\langle\langle\partial_t h(t)|\pi(t)\rangle\rangle$, respectively. Their difference defines the irreversible power, i.e., $P_{\mathrm{irr}}(t)\equiv P(t)-P^{(0)}(t)$~\cite{PhysRevLett.107.140404,PhysRevLett.113.260601}. Integrating $P_{\mathrm{irr}}(t)$ over the protocol duration $t\in[0,T]$ yields the IQW, i.e., $W_{\mathrm{irr}}\equiv\int_{0}^{T}P_{\mathrm{irr}}(t)\text{d}t$. Inserting $|\rho^{[n]}(s)\rangle\rangle$ into Eq.~\eqref{76}, one finds the IQW, up to the $n$th-order QAPT correction, is given by $W_{\mathrm{irr}}^{[n]}\equiv\sum_{p=1}^n W_{\mathrm{irr}}^{(p)}$, where
\begin{equation}
W_{\mathrm{irr}}^{(p)}=\frac{1}{T^p}\frac{1}{D}\int_0^1
\langle\langle\dot h(s)|\rho^{(p)}(s)\rangle\rangle\,\mathrm ds.
\label{77}
\end{equation}
Substituting Eqs.~\eqref{37} and~\eqref{44}-\eqref{46} into Eq.~\eqref{77}, we obtain the first- and second-order IQW as
\begin{equation}
W_{\mathrm{irr}}^{(1)}
=\frac1T\sum_{i=1}^M\sum_{\alpha=1}^{N-1}\int_0^1
\dot\Lambda_i(s)F_{i\alpha}(s)
\left[\frac{\Omega_{\alpha0}(s)}{\lambda_\alpha(s)}
-U_\alpha^{(0)}(s,0)\frac{\Omega_{\alpha0}(0)}{\lambda_\alpha(0)}\right]\mathrm ds,
\label{78}
\end{equation}
\begin{equation}
W_{\mathrm{irr}}^{(2)}
=\frac1{T^2}\sum_{i=1}^M\sum_{\alpha=1}^{N-1}\int_0^1
\dot\Lambda_i(s)F_{i\alpha}(s)\Bigg[
r_{\alpha0}^{(2)}(s)
+\sum_{\beta=1}^{N-1} U_{\beta}^{(0)}(s,0) r_{\alpha\beta}^{(2)}(s)\Bigg]\,\mathrm ds,
\label{79}
\end{equation}
where $F_{i\alpha}(s) \equiv D^{-1}\langle\langle\partial_i h(s)|\mathcal D_\alpha(s)\rangle\rangle$ with $\partial_i\equiv\partial/\partial\Lambda_i$ denotes the generalized force~\cite{Soriani2022}. The two terms in the integrand of Eqs.~\eqref{78} and~\eqref{79} represent the contributions from the slow-driving and the transient parts, respectively.

\subsection{Slow-driving contribution}\label{subsec:9A}

If one retains only the slow-driving part, the first- and second-order IQW respectively reduce to
\begin{equation}
W_{\mathrm{irr,slow}}^{(1)}
=\frac1T\int_0^1\sum_{i,j=1}^M\sum_{\alpha=1}^{N-1}
\dot\Lambda_i(s)F_{i\alpha}(s)\frac{\Omega_j^{\alpha0}(s)}{\lambda_\alpha(s)}
\dot\Lambda_j(s)\,\mathrm ds,
\label{80}
\end{equation}
\begin{equation}
W_{\mathrm{irr,slow}}^{(2)}
=\frac1{T^2}\int_0^1\Bigg[
\sum_{i,j=1}^M B_{ij}(s)\dot\Lambda_i(s)\ddot\Lambda_j(s)
+\sum_{i,j,k=1}^M
C_{ijk}(s)\dot\Lambda_i(s)\dot\Lambda_j(s)\dot\Lambda_k(s)\Bigg]\,\mathrm ds,
\label{81}
\end{equation}
where $\Omega_i^{\alpha\beta}(s) \equiv \langle\langle\mathcal E_\alpha(s)|\partial_i\mathcal D_\beta(s)\rangle\rangle$, $B_{ij}(s)=\sum_{\alpha=1}^{N-1}F_{i\alpha}(s)
\Omega_j^{\alpha0}(s)/\lambda_\alpha^2(s)$ and
\begin{equation}
C_{ijk}(s)
=\sum_{\alpha=1}^{N-1}\frac{F_{i\alpha}(s)}{\lambda_\alpha(s)}
\Bigg\{\partial_j\left[\frac{\Omega_k^{\alpha0}(s)}{\lambda_\alpha(s)}\right]
+\Omega_j^{\alpha\alpha}(s)\frac{\Omega_k^{\alpha0}(s)}{\lambda_\alpha(s)}+\sum_{\gamma=1,\gamma\ne\alpha}^{N-1}
\frac{\Omega_j^{\alpha\gamma}(s)\Omega_k^{\gamma0}(s)}{\lambda_\gamma(s)}\Bigg\}.
\label{82}
\end{equation}

By introducing a real and symmetric thermodynamic metric~\cite{Scandi2019thermodynamiclength} on the control parameter manifold as follows
\begin{equation}
g_{ij}[\boldsymbol\Lambda(s)]
\equiv \frac12\sum_{\alpha=1}^{N-1}
\left[F_{i\alpha}(s)\frac{\Omega_j^{\alpha0}(s)}{\lambda_\alpha(s)}
+F_{j\alpha}(s)\frac{\Omega_i^{\alpha0}(s)}{\lambda_\alpha(s)}\right],
\label{83}
\end{equation}
one immediately sees that Eq.~\eqref{80} satisfies the following inequality
\begin{equation}
W_{\mathrm{irr,slow}}^{(1)}
=\frac1T\int_0^1\sum_{i,j=1}^M
\dot\Lambda_i(s)g_{ij}[\boldsymbol\Lambda(s)]\dot\Lambda_j(s)\,\mathrm ds
\geqslant\frac{\mathscr L^2}{T},
\label{84}
\end{equation}
where
\begin{equation}
\mathscr L \equiv \int_0^1\sqrt{\sum_{i,j=1}^M
\dot\Lambda_i(s)g_{ij}[\boldsymbol\Lambda(s)]\dot\Lambda_j(s)}\,\mathrm ds
\label{85}
\end{equation}
is precisely the so-called thermodynamic length~\cite{PhysRevLett.51.1127,Scandi2019thermodynamiclength,PhysRevLett.99.100602} depending on the path in the parameter space. For a fixed path, the lower bound can be saturated by the optimal protocol with the constant irreversible power~\cite{PhysRevE.104.034117}. 

\begin{figure}[!htbp]
\centering
\includegraphics[width=0.45\linewidth]{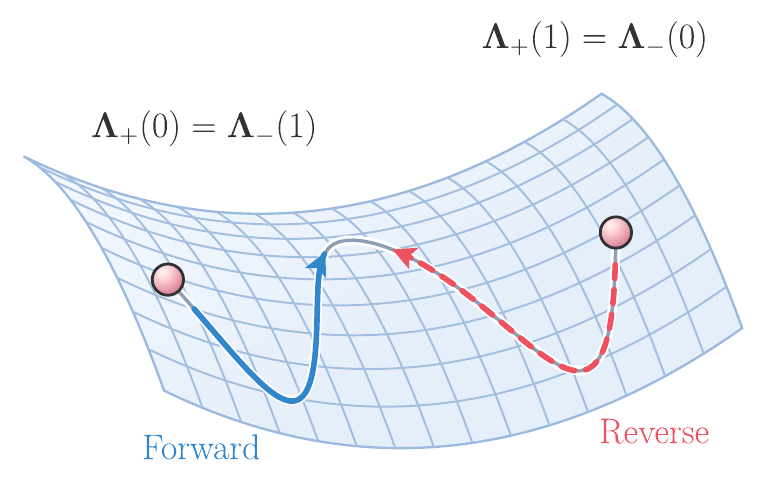}
\caption{Reversal of a prescribed path in control parameter space. The blue solid and red dashed arrows denote forward and reverse traversal of the same geometric path, respectively.}
\label{fig:protocol-reversal}
\end{figure}

From Eq.~\eqref{84}, one sees that $W_{\mathrm{irr,slow}}^{(1)}$ is quadratic in the protocol speeds $\dot{\boldsymbol\Lambda}$ and is invariant under reversal of the direction along the same path. To describe this conclusion more clearly, as illustrated in Fig.~\ref{fig:protocol-reversal}, we consider the forward driving protocol $\boldsymbol\Lambda_+(s)\equiv\boldsymbol\Lambda(s)$, which follows the path from $\boldsymbol\Lambda(0)$ to $\boldsymbol\Lambda(1)$, and the reverse driving protocol, $\boldsymbol\Lambda_-(s)\equiv\boldsymbol\Lambda(1-s)$, which traverses the same path in the opposite direction. One easily finds $\dot{\boldsymbol\Lambda}_{-}(s)=-\dot{\boldsymbol\Lambda}(1-s)$ and $\ddot{\boldsymbol\Lambda}_{-}(s)=\ddot{\boldsymbol\Lambda}(1-s)$, from which one straightforwardly proves $W_{\mathrm{irr,slow,+}}^{(1)}=W_{\mathrm{irr,slow,-}}^{(1)}$. 

However, this conclusion is established under the condition that all the higher-order corrections $W_{\mathrm{irr,slow}}^{(p>1)}$ are fully neglected. If these higher-order corrections are taken into account, the directional asymmetry becomes significant~\cite{Blaber2020,fei2026berryphaseinducedchiralitythermodynamics}. To see this, we turn to investigate the directional asymmetry of $W_{\mathrm{irr,slow}}^{(p)}$ with $p>1$.

When the driving protocol is traversed in reverse, we have $\mathbb L_-^{\mathrm D}(s)=\mathbb L_+^{\mathrm D}(1-s)$ and $|\pi_-(s)\rangle\rangle=|\pi_+(1-s)\rangle\rangle$. On the other hand, using Eq.~\eqref{66}, we find
$|\rho_{\mathrm{slow},-}^{(p)}(s)\rangle\rangle
=(-1)^p|\rho_{\mathrm{slow},+}^{(p)}(1-s)\rangle\rangle$,
which means each application of $\mathbb L^{\mathrm D}\mathrm d/\mathrm ds$ supplies one additional minus sign under reversal. Since $\langle\langle\dot h_-(s)|=-\langle\langle\dot h_+(1-s)|$, by changing the integration variable $s\rightarrow 1-s$ in Eq.~\eqref{77}, one proves that
\begin{equation}
W_{\mathrm{irr,slow},-}^{(p)}=(-1)^{p+1}W_{\mathrm{irr,slow},+}^{(p)}.
\label{86}
\end{equation}
Consequently, the odd-order corrections are invariant under reversal of the driving direction, whereas the even-order corrections change sign under such a reversal. This result means that, although the first-order slow-driving IQW is direction independent, $W_{\mathrm{irr,slow}}^{(2)}$ exhibits the directional asymmetry.

\subsection{Chiral IQW difference induced by directional asymmetry}\label{subsec:9B}

Eq.~\eqref{86} holds under the condition where the transient contribution is fully neglected. If one considers both the slow-driving and the transient contributions in Eq.~\eqref{78}, the first-order correction alone is sufficient to obtain the chiral IQW difference $\Delta W_{\mathrm{irr}}^{(n)}\equiv W_{\mathrm{irr},+}^{(n)}-W_{\mathrm{irr},-}^{(n)}$ as
\begin{equation}
\Delta W_{\mathrm{irr}}^{(1)}
=-\frac1T\sum_{i=1}^M\sum_{\alpha=1}^{N-1}\int_0^1
\dot\Lambda_{i,+}(s)F_{i\alpha,+}(s)\Bigg[U_{\alpha,+}^{(0)}(s,0)
\frac{\Omega_{\alpha0,+}(0)}{\lambda_{\alpha,+}(0)}-U_{\alpha,-}^{(0)}(1-s,0)
\frac{\Omega_{\alpha0,+}(1)}{\lambda_{\alpha,+}(1)}\Bigg]\,\mathrm ds,
\label{87}
\end{equation}
which is due exclusively to the initial-state-dependent transient contribution. Using Eqs.~\eqref{79} and~\eqref{86}, we obtain the second-order chiral IQW difference as
\begin{equation}
\begin{aligned}
\Delta W_{\mathrm{irr}}^{(2)}
=&2W_{\mathrm{irr,slow},+}^{(2)}+\frac1{T^2}\sum_{i=1}^M\sum_{\alpha,\beta=1}^{N-1}
\int_0^1\dot\Lambda_{i,+}(s)F_{i\alpha,+}(s)\Big[
U_{\beta,+}^{(0)}(s,0)r_{\alpha\beta,+}^{(2)}(s)
+U_{\beta,-}^{(0)}(1-s,0)r_{\alpha\beta,-}^{(2)}(1-s)
\Big]\,\mathrm ds,
\end{aligned}
\label{88}
\end{equation}
where the first term is from the slow-driving contribution, while the remaining terms induced by directional asymmetry describe the transient contributions.

As an illustrative example (Example IV), we consider a dissipative two-level system driven by a uniformly precessing magnetic field. The Hamiltonian of the two-level system is given by $\hat H(t)=-\omega\boldsymbol n(t)\cdot\hat{\boldsymbol\sigma}/2$~\cite{fei2026berryphaseinducedchiralitythermodynamics}, where $\hat{\boldsymbol{\sigma}}=(\hat{\sigma}_x,\hat{\sigma}_y,\hat{\sigma}_z)$ is the vector of Pauli matrices and $\boldsymbol{n}(t)=[\sin\theta\cos\varphi_\eta(t),\sin\theta\sin\varphi_\eta(t),\cos\theta]$ with the polar angle $\theta$ being fixed while the azimuthal angle $\varphi_\eta(t)$ varies in time. Specifically, we assume the azimuthal angle increases linearly with time $t$ over a total time $T$, i.e., $\varphi_\eta(t)=\kappa_\eta t/T$ with $\kappa_\eta\equiv2\pi\eta$. The sign factor $\eta=\pm1$ determines the direction of precession. When the effects of environmental noise are taken into account, the decoherence dynamics of the two-level system can be described by the following thermal-reset master equation~\cite{Tavakoli2018,HaackJoye2021}
\begin{equation}
\frac{\mathrm d\rho(t)}{\mathrm dt}
=-\mathrm i[\hat H(t),\rho(t)]+\Gamma[\pi(t)-\rho(t)],
\label{89}
\end{equation}
where $\Gamma>0$ is the thermal reset rate. The corresponding Liouvillian superoperator is given by
\begin{equation}
\mathbb L(s)=
\begin{bmatrix}
0&0&0&0\\
\Gamma\tilde{\Delta}\sin\theta\cos\varphi_\eta(s)&-\Gamma&\omega\cos\theta&-\omega\sin\theta\sin\varphi_\eta(s)\\
\Gamma\tilde{\Delta}\sin\theta\sin\varphi_\eta(s)&-\omega\cos\theta&-\Gamma&\omega\sin\theta\cos\varphi_\eta(s)\\
\Gamma\tilde{\Delta}\cos\theta&\omega\sin\theta\sin\varphi_\eta(s)&-\omega\sin\theta\cos\varphi_\eta(s)&-\Gamma
\end{bmatrix},
\label{90}
\end{equation}
where $\tilde{\Delta}=\tanh(\varsigma\omega/2)$. The four eigenvalues of $\mathbb L(s)$ are $\lambda_0=0$, $\lambda_1=-\Gamma$ and $\lambda_\pm=-\Gamma\pm\mathrm i\omega$. The right generalized eigenvectors are
\begin{equation}
\begin{aligned}
|\mathcal D_0(s)\rangle\rangle
&=|\pi(s)\rangle\rangle
=\begin{bmatrix}1&\tilde{\Delta}\sin\theta\cos\varphi_\eta(s)&\tilde{\Delta}\sin\theta\sin\varphi_\eta(s)&\tilde{\Delta}\cos\theta\end{bmatrix}^{\mathrm T},\\
|\mathcal D_1(s)\rangle\rangle
&=\begin{bmatrix}0&\sin\theta\cos\varphi_\eta(s)&\sin\theta\sin\varphi_\eta(s)&\cos\theta\end{bmatrix}^{\mathrm T},\\
|\mathcal D_\pm(s)\rangle\rangle
&=\begin{bmatrix}0&\cos\theta\cos\varphi_\eta(s)\mp\mathrm i\sin\varphi_\eta(s)&\cos\theta\sin\varphi_\eta(s)\pm\mathrm i\cos\varphi_\eta(s)&-\sin\theta\end{bmatrix}^{\mathrm T},
\end{aligned}
\label{91}
\end{equation}
and the corresponding left generalized eigenvectors are
\begin{equation}
\begin{aligned}
\langle\langle\mathcal E_0(s)|
&=\begin{bmatrix}1&0&0&0\end{bmatrix},\qquad
\langle\langle\mathcal E_1(s)|
=\begin{bmatrix}-\tilde{\Delta}&\sin\theta\cos\varphi_\eta(s)&\sin\theta\sin\varphi_\eta(s)&\cos\theta\end{bmatrix},\\
\langle\langle\mathcal E_\pm(s)|
&=\frac12\begin{bmatrix}0&\cos\theta\cos\varphi_\eta(s)\pm\mathrm i\sin\varphi_\eta(s)&\cos\theta\sin\varphi_\eta(s)\mp\mathrm i\cos\varphi_\eta(s)&-\sin\theta\end{bmatrix}.
\end{aligned}
\label{92}
\end{equation}
As long as $\omega>0$, the four eigenvalues are distinct, so the Liouvillian spectrum is non-degenerate. The non-degenerate QAPT in Sec.~\ref{sec:5} therefore can be safely applied here.

Considering the quantum system is initially prepared in its thermal state, we find
\begin{equation}
\begin{aligned}
W_{\mathrm{irr},\eta}^{(1)}
={}&\frac{\mathscr L^2}{T}
+\frac{\tilde{\Delta}\omega\kappa_\eta^2\sin^2\theta}
{2(\omega^2+\Gamma^2)(\Gamma^2+\widetilde\omega_\eta^2)T^2}
\Big\{(\omega\widetilde\omega_\eta-\Gamma^2)
\big[1-\mathrm e^{-\Gamma T}\cos(\widetilde\omega_\eta T)\big]-\Gamma(\omega+\widetilde\omega_\eta)
\mathrm e^{-\Gamma T}\sin(\widetilde\omega_\eta T)\Big\},
\end{aligned}
\label{93}
\end{equation}
where $\mathscr L^2=\kappa_{\eta}^{2}\tilde{\Delta}\omega\Gamma\sin^{2}\theta/[2(\omega^{2}+\Gamma^{2})]$ and $\widetilde\omega_\eta \equiv \omega+\eta\Phi/T$. The first term in the above expression, which comes from the slow-driving contribution, is directionally symmetric; whereas the second term, arising from the transient contribution, contains the direction-dependent accumulated phase $\omega T+\eta\Phi$. The corresponding first-order chiral IQW difference reads
\begin{equation}
\begin{aligned}
\Delta W_{\mathrm{irr}}^{[1]}
={}&\frac{4\pi^2\tilde{\Delta}\omega\sin^2\theta}
{(\omega^2+\Gamma^2)T^2(\Gamma^2+\widetilde\omega_+^2)(\Gamma^2+\widetilde\omega_-^2)}
\Bigg\{\frac{\omega\Phi}{T}
\left(3\Gamma^2-\omega^2+\frac{\Phi^2}{T^2}\right)
\big[1-\mathrm e^{-\Gamma T}\cos(\omega T)\cos\Phi\big]\\
&+\frac{\Gamma\Phi}{T}
\left(3\omega^2-\Gamma^2-\frac{\Phi^2}{T^2}\right)
\mathrm e^{-\Gamma T}\sin(\omega T)\cos\Phi\\
&+(\omega^2+\Gamma^2)\mathrm e^{-\Gamma T}\sin\Phi
\left[(\omega^2+\Gamma^2)\sin(\omega T-\phi)
-\frac{\Phi^2}{T^2}\sin(\omega T)\right]\Bigg\},
\end{aligned}
\label{94}
\end{equation}
where $\Delta W_{\mathrm{irr}}^{[n]}\equiv W_{\mathrm{irr},+}^{[n]}-W_{\mathrm{irr},-}^{[n]}$, $\Phi \equiv 2\pi\cos\theta$ is the Berry phase difference between the two instantaneous energy eigenstates~\cite{Berry1984} and $\phi=2\arctan(\Gamma/\omega)$ is the dissipation-induced phase. Equation~\eqref{94} thus gives an explicit realization of the directional asymmetry predicted by Eq.~\eqref{87}. Further considering higher-order corrections, we find
\begin{equation}
\begin{aligned}
W_{\mathrm{irr},\eta}^{(2)}
={}&-\frac{\tilde{\Delta}\Gamma\omega^2\kappa_\eta^3\sin^2\theta\cos\theta}
{(\omega^2+\Gamma^2)^2T^2}\\
&+\frac{\tilde{\Delta}\omega\kappa_\eta^3\sin^2\theta\cos\theta}
{2(\omega^2+\Gamma^2)(\Gamma^2+\widetilde\omega_\eta^2)T^3}
\Big\{\Gamma\sin\phi-\widetilde\omega_\eta\cos\phi-\mathrm e^{-\Gamma T}
\big[\Gamma\sin(\phi-\widetilde\omega_\eta T)
-\widetilde\omega_\eta\cos(\phi-\widetilde\omega_\eta T)\big]\Big\}\\
&+\frac{\tilde{\Delta}\kappa_\eta^4\sin^4\theta}
{4(\omega^2+\Gamma^2)(\Gamma^2+\widetilde\omega_\eta^2)^2T^4}
\Bigg\{
\Gamma\big[2\omega\widetilde\omega_\eta-\Gamma^2+\widetilde\omega_\eta^2\big]
\mathrm e^{-\Gamma T}\big[(1+\Gamma T)\sin(\widetilde\omega_\eta T)
-\widetilde\omega_\eta T\cos(\widetilde\omega_\eta T)\big]\\
&+\big[\omega(\Gamma^2-\widetilde\omega_\eta^2)+2\Gamma^2\widetilde\omega_\eta\big]\Big\{1-\mathrm e^{-\Gamma T}
\big[(1+\Gamma T)\cos(\widetilde\omega_\eta T)
+\widetilde\omega_\eta T\sin(\widetilde\omega_\eta T)\big]\Big\}
\Bigg\}.
\end{aligned}
\label{95}
\end{equation}
The corresponding chiral IQW difference up to the second order reads
\begin{equation}
\begin{aligned}
\Delta W_{\mathrm{irr}}^{[2]}
={}&\frac{4\pi^2\tilde{\Delta}\omega\sin^2\theta}{(\omega^2+\Gamma^2)T^2}
\left[\mathrm e^{-\Gamma T}\sin\Phi\sin(\omega T-\phi)-\Phi\sin\phi\right]\\
&+\frac{8\pi^2\tilde{\Delta}\omega\sin^2\theta\,\Phi}{(\omega^2+\Gamma^2)T^2}
\int_0^1\mathrm e^{-\Gamma Ts}\sin(\phi-\omega Ts)\cos(\Phi s)\,\mathrm ds\\
&+\frac{8\pi^4\tilde{\Delta}\sin^4\theta}{(\omega^2+\Gamma^2)T^2}
\int_0^1s\mathrm e^{-\Gamma Ts}
\big[\Gamma\cos(\omega Ts)-\omega\sin(\omega Ts)\big]\sin(\Phi s)\,\mathrm ds,
\end{aligned}
\label{96}
\end{equation}
where the first term reproduces the same result reported in Ref.~\cite{fei2026berryphaseinducedchiralitythermodynamics}.

To build a clearer physical picture, we examine the above results in two opposite limits. We first consider the unitary limit $\Gamma\to0^+$, in which Eqs.~\eqref{93} and~\eqref{95} respectively reduce to
\begin{equation}
\lim_{\Gamma\to0^+}W_{\mathrm{irr},\eta}^{(1)}
={}\frac{\tilde{\Delta}\kappa_\eta^2\sin^2\theta}{2\widetilde\omega_\eta T^2}
\big[1-\cos(\widetilde\omega_\eta T)\big],
\label{97}
\end{equation}
\begin{equation}
\lim_{\Gamma\to0^+}W_{\mathrm{irr},\eta}^{(2)}
=-\frac{\tilde{\Delta}\kappa_\eta^3\sin^2\theta\cos\theta}{2\omega\widetilde\omega_\eta T^3}
\big[1-\cos(\widetilde\omega_\eta T)\big]
+\frac{\tilde{\Delta}\kappa_\eta^4\sin^4\theta}{4\omega\widetilde\omega_\eta^2T^4}
\left[\widetilde\omega_\eta T\sin(\widetilde\omega_\eta T)
+\cos(\widetilde\omega_\eta T)-1\right].
\label{98}
\end{equation}
From Eq.~\eqref{97}, one sees that the first-order IQW in the unitary regime manifests the general $1/T^2$ scaling relation. It can be divided into the mean part and the oscillating part~\cite{PhysRevE.100.062140}. Specifically, in the regime of $\omega T\gg2\pi$, we find
\begin{equation}
\lim_{\Gamma\to0^+}\Delta W_{\mathrm{irr}}^{[1,2]}
=\frac{4\pi^2\tilde{\Delta}\sin^2\theta}{\omega T^2}\sin(\omega T)\sin\Phi+O(T^{-3}),
\label{99}
\end{equation}
which oscillates with $\omega T$. The leading-order term of Eq.~\eqref{99} is proportional to $\sin\Phi$, which suggests the directional-asymmetry-induced chirality is closely related to the Berry phase~\cite{fei2026berryphaseinducedchiralitythermodynamics}.

The second one is the dissipative limit $\Gamma T\gg1$. In this limit, the chiral IQW differences up to the first and second order, respectively, reads
\begin{equation}
\Delta W_{\mathrm{irr}}^{[1]}
\simeq\frac{4\pi^2\tilde{\Delta}\omega^2\sin^2\theta\,\Phi(3\Gamma^2-\omega^2)}
{(\omega^2+\Gamma^2)^3T^3},
\label{100}
\end{equation}
\begin{equation}
\Delta W_{\mathrm{irr}}^{[2]}
\simeq-\frac{8\pi^2\tilde{\Delta}\Gamma\omega^2\sin^2\theta\,\Phi}
{(\omega^2+\Gamma^2)^2T^2}
+\frac{8\pi^2\tilde{\Delta}\omega^2\sin^2\theta\,\Phi(3\Gamma^2-\omega^2)}
{(\omega^2+\Gamma^2)^3T^3}.
\label{101}
\end{equation}
The leading-order term in $\Delta W_{\mathrm{irr}}^{[2]}$, namely the $O(T^{-2})$-term, is in good agreement with the result reported in Ref.~\cite{fei2026berryphaseinducedchiralitythermodynamics}. However, our result contains the $O(T^{-3})$-terms, which come from the transient contributions. It should be emphasized here that our results do not require the path in control parameter space to be closed, which is different from that of Ref.~\cite{fei2026berryphaseinducedchiralitythermodynamics}. In this sense, our result is a non-trivial generalization.

\subsection{Experimental feasibility}\label{subsec:9C}

A possible experimental platform for testing our theoretical predictions on the chiral IQW is trapped $^{171}\mathrm{Yb}^{+}$ ion~\cite{Zhang2023sync,Hu2020}. The effective Hamiltonian of trapped ion reads $\hat{H}_{\text{ion}}(t)=[\Delta_{\mathrm{mw}}\hat{\sigma}_z+\Omega(\cos\varphi_{\rm mw}\hat{\sigma}_x+\sin\varphi_{\rm mw}\hat{\sigma}_y)]/2$~\cite{Zhang2023sync}, where $\Delta_{\mathrm{mw}}=-\omega\cos\theta$, $\Omega=\omega\sin\theta$ and $\varphi_{\rm mw}(t)=\kappa_\eta t/T+\pi$. All these parameters can be controlled by microwaves~\cite{Zhang2023sync}. On the other hand, the thermal-reset channel in Eq.~\eqref{89} can be realized equivalently by using three experimentally feasible decoherence channels as follows:
$\mathfrak D[\rho]=\Gamma p_e\mathfrak D[\hat\sigma_+(t)]\rho+\Gamma(1-p_e)\mathfrak D[\hat\sigma_-(t)]\rho+\Gamma/4\mathfrak D[\hat\sigma_z(t)]\rho$ with $p_e = [1+\exp(\varsigma\omega)]^{-1}$ being the excited-state thermal population. Here, the excitation rate $\Gamma p_e$ and relaxation rate $\Gamma(1-p_e)$ can be controlled by independently adjusting the corresponding optical pumping processes~\cite{Zhang2023sync}, while the pure dephasing rate $\Gamma$ can be engineered using the Gaussian noise frequency modulation microwave technique~\cite{Hu2020}. 

The exact expression of mean quantum work for the driving direction $\eta$ is then given by
\begin{equation}\label{102}
W_\eta =
\frac{\eta\pi\omega\sin\theta}{T}
\int_0^T \mathrm{d}t\,
\left[
\langle\hat{\sigma}_x(t)\rangle\sin\varphi_\eta(t)
-
\langle\hat{\sigma}_y(t)\rangle\cos\varphi_\eta(t)
\right],
\end{equation}
where the time-dependent Bloch components $\langle\hat{\sigma}_x(t)\rangle$ and 
$\langle\hat{\sigma}_y(t)\rangle$ can be measured by applying quantum state tomography~\cite{Zhang2023sync}. Independent experimental repetitions at different sampling times yield $\langle\hat{\sigma}_x(t)\rangle$ and 
$\langle\hat{\sigma}_y(t)\rangle$, from which the mean 
quantum work is reconstructed through numerical integration, following the measurement procedure employed in Ref.~\cite{Bu2024}. By reversing the microwave phase ramp and varying the protocol duration $T$, one can extract the chiral IQW difference and investigate its dependence on the driving duration. In particular, the unitary regime is expected to exhibit an oscillatory behavior, as predicted by Eq.~\eqref{99}. In the dissipative regime, the leading contribution scales as $T^{-2}$, in accordance with Eq.~\eqref{101}. Using the experimentally accessible parameters in Ref.~\cite{Zhang2023sync}: $\omega/2\pi=1.25~\mathrm{kHz}$,
$\Gamma/\omega=1/\sqrt{3}$, $T=2.5~\mathrm{ms}$,
$\cos\theta=1/4$ and $\varsigma\omega=2$. The chiral IQW difference is estimated to be $|\Delta W_{\mathrm{irr}}|/h_{\text{p}}\simeq80~\mathrm{Hz}$
in the dissipative regime and $|\Delta W_{\mathrm{irr}}|/h_{\text{p}}\simeq70~\mathrm{Hz}$ in the unitary regime with $h_{\text{p}}$ being the Planck constant. Both estimates indicate that the predicted chiral IQW difference is sufficiently large within the current experimental precision~\cite{Bu2024}.

\section{Discussion and Conclusion}\label{sec:10}
In summary, we develop an alternative perturbative expansion technique QAPT, which yields analytical solutions for the dissipative dynamics of open quantum systems governed by a convolutionless quantum master equation. Treating the inverse of the total evolution time, i.e., $1/T$, as a small parameter, we construct a perturbative expansion of the reduced density matrix in terms of $1/T$. The lowest-order solution reproduces the traditional adiabatic approximation in open quantum systems, in which distinct generalized eigenspaces evolve independently. Going beyond the limitations of this approximation, our proposed QAPT systematically incorporates the nonadiabatic effects, which are encoded in the couplings between different generalized eigenspaces, through a recursion relation. Illustrated by three examples (Example I, II and III), we demonstrate that this recursion equation can be analytically solved order by order and establish a consistent prescription for the initial-state conditions, which ensures that the higher-order corrections do not alter the prescribed initial state. This feature makes our proposed QAPT superior to the previous SDPT, thereby yielding an accurate description of both the short-time transient regime and the long-time steady state. Applying our proposed QAPT to the study of finite-time thermodynamic processes (Example IV), we find a novel phenomenon of directional-anomaly-induced chiral quantum work, which cannot be explained by the conventional quantum adiabatic approximation.

Although this issue does not arise in any of the examples presented in this paper, discarding the higher-order correction terms of QAPT may cause the truncated density matrix to fail to satisfy the positive-semidefinite condition in certain parameter regimes. Similar non-positivity issues in truncated density matrices have also been observed in various perturbative treatments~\cite{Li2014}, numerical algorithms~\cite{PhysRevE.100.053305}, and quantum tomography~\cite{James2001}. Several schemes have been proposed to address this problem~\cite{PhysRevA.63.040303,AILvovsky_2004,Li2014}. However, a detailed discussion of this point is beyond the main scope of this paper.

The present theoretical framework may be generalized to the classical continuous-time Markov process on finite-state spaces. Replacing the density matrix with the probability vector and the Liouvillian superoperator with the time-dependent rate matrix yields the corresponding classical master equation. Provided that the rate matrix is diagonalizable throughout the evolution, our proposed QAPT yields finite-time corrections to the probabilities and to the expectation values of state observables~\cite{Mandal_2016,PhysRevE.106.064119}.

As the dynamics of open quantum systems driven by time-dependent external fields becomes increasingly important in various fields~\cite{PhysRevLett.122.250402,RevModPhys.79.53,RevModPhys.91.045001,PhysRevApplied.16.044028}, we expect that our proposed methodology will guide the design of quantum-control protocols beyond the limits of the adiabatic regime. As a systematic analytical tool for assessing the combined effects of nonadiabatic transitions and environmental coupling, the present QAPT will be of interest to researchers attempting to control open quantum systems via time-dependent external fields. Two possible directions for future research are listed here. First, it would be interesting to investigate whether the QAPT can calculate the nonadiabatic corrections to the geometric phases of various open quantum systems order by order. A closely related goal is to develop experimental protocols for probing these geometric phases and their finite-time corrections~\cite{PhysRevA.73.062101,PhysRevA.76.052112}. Second, the QAPT may find applications in the design and optimization of finite-time quantum heat engines~\cite{PhysRevE.100.032144,PhysRevLett.129.170602,PhysRevE.105.044120,Uusnakki2026}, which involves the optimization problem of IQW.

\section{Acknowledgments}\label{sec:11}
This work is supported by the National Natural Science Foundation of China (Grants Nos. 12375015, 12275109 and 12247101), the Innovation Program for Quantum Science and Technology of China (Grant No. 2023ZD0300904), the Gansu Science and Technology Leading Talent Program (Grant No. 26RCKA011), the Natural Science Foundation of Gansu Province (Grant No. 25JRRA799) and the Fundamental Research Funds for the Central Universities (Grant No. lzujbky-2026-jdzx02).

\appendix
\section{Higher-order adiabatic approximation method for closed quantum systems}\label{app:A}

The higher-order adiabatic approximation method is a systematic perturbative approach for solving the time-dependent Schr\"{o}dinger equation, with the adiabatic approximation as its zeroth-order solution~\cite{PhysRevA.78.052508,PhysRevLett.104.170406}. In this appendix, we briefly review
this method for a general degenerate system. This formulation provides both inspiration and a useful contrast for our construction of the QAPT in open quantum systems.

Let us consider a $D$-dimensional Hilbert space spanned by the instantaneous eigenstates of a time-dependent Hamiltonian $\hat H(s)$, which satisfy the Schrödinger equation $\hat H(s)|n^{(g_n)}(s)\rangle=E_n(s)|n^{(g_n)}(s)\rangle$, with $n=0,1,\ldots,N_{\text{H}}-1$ and $g_n=0,1,\ldots,d_n-1$. Here, $N_\text{H}$ denotes the number of distinct eigenvalues and $d_n$ is the dimension of the eigenspace associated with $E_n(s)$. As with the open-quantum-system case, we assume that $d_n$ remains constant. 

In terms of the rescaled time $s=vt$, with $v=1/T$, the Schr\"{o}dinger equation reads $\mathrm{i}v|\dot\Psi(s)\rangle=\hat H(s)|\Psi(s)\rangle$.
We introduce the ansatz $|\Psi(s)\rangle=\sum_{p=0}^{\infty}v^p|\Psi^{(p)}(s)\rangle$, where
\begin{equation}
 |\Psi^{(p)}(s)\rangle=\sum_{n,m=0}^{N_{\mathrm H}-1}
 \mathrm{e}^{-\mathrm{i}\omega_m(s)/v}B_{mn}^{(p)}(s)|n(s)\rangle .
 \label{A1}
\end{equation}
Here, $|n(s)\rangle\equiv[|n^{(0)}(s)\rangle,|n^{(1)}(s)\rangle,\ldots,
|n^{(d_n-1)}(s)\rangle]^{\text{T}}$, $\omega_n(s)\equiv\int_0^s E_n(\xi)\,\mathrm{d}\xi$ is the dynamical phase and $B_{mn}^{(p)}(s)$ are $d_n\times d_n$ coefficient matrices. For a given prescribed initial state, it can be expressed as $|\Psi(0)\rangle=\sum_n r_n(0)|n(0)\rangle$, where $r_n(0)$ is the row vector of initial amplitudes in the $n$th eigenspace. To ensure that the zeroth-order term reproduces the degenerate
adiabatic approximation 
\begin{equation}
|\Psi^{(0)}(s)\rangle=\sum^{N_{\mathrm H}-1}_{n=0} \mathrm{e}^{-\mathrm{i}\omega_n(s)/v} r_n(0)U^{(n)}(s)|n(s)\rangle
\label{A2}
\end{equation}
and that the higher-order terms do not
alter the prescribed initial state, we impose $B_{mn}^{(0)}(s)=\delta_{nm}r_n(0)U^{(n)}(s)$ and
\begin{equation}
B_{nn}^{(p)}(0)=-\sum^{N_{\mathrm H}-1}_{m=0,m\ne n}B_{mn}^{(p)}(0),
\label{A3}
\end{equation}
for $p\geqslant 1$. Here, the Wilczek-Zee matrix $U^{(n)}(s)$ satisfies $\dot U^{(n)}(s)+U^{(n)}(s)M^{(nn)}(s)=0$ with $U^{(n)}(0)=\mathds{1}_{d_n}$ and $[M^{(kn)}(s)]_{h_k g_n} \equiv\langle n^{(g_n)}(s)|\dot k^{(h_k)}(s)\rangle$ being the Wilczek-Zee connection. Substituting Eq.~\eqref{A1} into the Schr\"{o}dinger equation, one finds the following recursive relation
\begin{equation}
 \mathrm{i}\Delta_{mn}(s)B_{mn}^{(p+1)}(s)=
 \dot B_{mn}^{(p)}(s)+\sum_{k=0}^{N_{\mathrm H}-1}
 B_{mk}^{(p)}(s)M^{(kn)}(s).
 \label{A4}
\end{equation}
For $m\ne n$, Eq.~\eqref{A4} determines
the off-diagonal coefficients algebraically. For $m=n$, it gives an inhomogeneous differential equation for $B_{nn}^{(p)}(s)$, whose initial value is determined by the initial-state condition of Eq.~\eqref{A3}. Thus, all the coefficient matrices can be determined recursively order by order. The corresponding first-order correction to Eq.~\eqref{A2} is given by~\cite{PhysRevLett.104.170406}
\begin{equation}
\begin{aligned}
 |\Psi^{(1)}(s)\rangle={}&
 \mathrm{i}\sum_{n,m=0,\,m\ne n}^{N_{\mathrm H}-1}\mathrm{e}^{-\mathrm{i}\omega_m(s)/v}
 r_m(0)\frac{U^{(m)}(s)M^{(mn)}(s)}{\Delta_{nm}(s)}|n(s)\rangle\\
 &-\mathrm{i}\sum_{n,m=0,\,m\ne n}^{N_{\mathrm H}-1}\mathrm{e}^{-\mathrm{i}\omega_n(s)/v}
 r_m(0)\frac{W_1^{(mn)}(0)U^{(n)}(s)}{\Delta_{nm}(0)}|n(s)\rangle\\
 &+\mathrm{i}\sum_{n,m=0,\,m\ne n}^{N_{\mathrm H}-1}\mathrm{e}^{-\mathrm{i}\omega_n(s)/v}
 r_n(0)J^{(nmn)}(s)U^{(n)}(s)|n(s)\rangle,
\end{aligned}
\label{A5}
\end{equation}
where
$W_1^{(mn)}(s)\equiv U^{(m)}(s)M^{(mn)}(s)U^{(n)\dagger}(s)$, $W_2^{(nmn)}(s)\equiv U^{(n)}(s)M^{(nm)}(s)M^{(mn)}(s)U^{(n)\dagger}(s)$ and $J^{(nmn)}(s)\equiv\int_0^sW_2^{(nmn)}(\xi)/\Delta_{nm}(\xi)\,\mathrm{d}\xi$.
When all eigenspaces are one dimensional, the Wilczek--Zee phase factor reduces to the Berry phase factor, and the Wilczek--Zee connection reduces to the Berry connection $\Omega_{nm}(s)\equiv\langle n(s)|\dot m(s)\rangle$. With these reductions, the above formulation recovers the non-degenerate result reported in Ref.~\cite{PhysRevA.78.052508}. The corresponding recursive relation reads
\begin{equation}
\mathrm i\Delta_{nm}(s)r_{nm}^{(p+1)}(s)
+\dot r_{nm}^{(p)}(s)
+[\Omega_{nn}(s)-\Omega_{mm}(s)]r_{nm}^{(p)}(s)
+\sum_{k=0,k\ne n}^{D-1}\Omega_{nk}(s)r_{km}^{(p)}(s)=0,
\label{A6}
\end{equation}
and the corresponding first-order correction is given by
\begin{equation}
\begin{aligned}
|\Psi^{(1)}(s)\rangle
={}&\mathrm i\sum_{n,m=0,m\ne n}^{D-1}
\mathrm e^{-\mathrm i\omega_n(s)/v}\mathrm e^{\mathrm i\gamma_n(s)}
J_{mn}(s)r_n(0)|n(s)\rangle\\
&+\mathrm i\sum_{n,m=0,m\ne n}^{D-1}
\mathrm e^{-\mathrm i\omega_m(s)/v}\mathrm e^{\mathrm i\gamma_m(s)}
\frac{\Omega_{nm}(s)}{\Delta_{nm}(s)}r_m(0)|n(s)\rangle\\
&-\mathrm i\sum_{n,m=0,m\ne n}^{D-1}
\mathrm e^{-\mathrm i\omega_n(s)/v}\mathrm e^{\mathrm i\gamma_n(s)}
\frac{\Omega_{nm}(0)}{\Delta_{nm}(0)}r_m(0)|n(s)\rangle,
\end{aligned}
\label{A7}
\end{equation}
where $J_{mn}(s)\equiv\int_0^s|\Omega_{mn}(\xi)|^2/\Delta_{mn}(\xi)\,\mathrm d\xi$.

To elucidate the connection between the higher-order adiabatic approximation method for closed quantum systems~\cite{PhysRevA.78.052508,PhysRevLett.104.170406} and our QAPT for open quantum systems, we summarize their 
similarities and differences in Table~\ref{tab:apt-comparison}.
Both methods use $v=1/T$ as the perturbation parameter with the traditional adiabatic approximation as their zeroth-order solutions. Nonadiabatic corrections are incorporated order by order through recursive relations, together with self-consistent initial-state conditions.

\begin{table}[!htbp]
\caption{Correspondence between the higher-order adiabatic approximation method for closed quantum systems and our proposed QAPT for open quantum systems.}
\label{tab:apt-comparison}
\centering
\small
\renewcommand{\arraystretch}{1.30}
\setlength{\tabcolsep}{5pt}
\begin{tabular}{@{}p{0.22\linewidth}p{0.39\linewidth}p{\dimexpr0.39\linewidth-4\tabcolsep\relax}@{}}
\hline\hline
 & Higher-order adiabatic approximation method & QAPT\\
\hline
Equation of motion &
  $\mathrm{i}v\lvert\dot{\Psi}(s)\rangle=\hat H(s)\lvert\Psi(s)\rangle$ &
  $v|\dot{\rho}(s) \rangle \rangle =\mathbb{L}(s)|\rho(s)\rangle \rangle$ \\
State space & Hilbert space ($D$-dimensional) &
  Hilbert-Schmidt space ($D^2$-dimensional) \\
Instantaneous basis & $|n(s)\rangle\equiv[|n^{(0)}(s)\rangle,\ldots,
|n^{(d_n-1)}(s)\rangle]^T$ &
$D_\alpha(s)=[|\mathcal D_\alpha^{(1)}(s)\rangle\rangle,\cdots,|\mathcal D_\alpha^{(d_\alpha)}(s)\rangle\rangle]$ \\
Eigenvalue & $E_n\in\mathbb{R}$ &
  $\lambda_\alpha\in\mathbb{C}$ \\
Geometric phase&
  Berry phase; Wilczek-Zee phase &
  Generalized Berry phase~\cite{PhysRevA.73.062101} \\
Adiabatic approximation &
  Eq.~\eqref{A2} &
  Eq.~\eqref{19} \\  
Ansatz &
  $|\Psi(s)\rangle=\sum_{p=0}^{\infty}v^p|\Psi^{(p)}(s)\rangle$; Eq.~\eqref{A1} &
  $|\rho(s)\rangle\rangle=\sum_{p=0}^{\infty}v^p |\rho^{(p)}(s)\rangle\rangle$; Eq.~\eqref{21} \\  
Recursive relation &
  Eq.~\eqref{A4} &
  Eq.~\eqref{22} \\
Initial-state condition &
  Eq.~\eqref{A3} &
  Eq.~\eqref{31} and Eq.~\eqref{32} \\
First-order correction &
  Eq.~\eqref{A5} and Eq.~\eqref{A7} &
  Eq.~\eqref{41} and Eq.~\eqref{50} \\
\hline\hline
\end{tabular}
\end{table}

\section{Sylvester superoperator}\label{app:B}

In this appendix, we derive the expression of $\mathcal S_{\alpha\beta}^{-1}(X)$ if the Sylvester superoperator $\mathcal S_{\alpha\beta}(X)$ is invertible. Substituting two blocks $J_\alpha=\lambda_\alpha\mathds{1}_{d_\alpha}+N_\alpha$ and $J_\beta=\lambda_\beta\mathds{1}_{d_\beta}+N_\beta$ into Eq.~\eqref{23}, one finds
\begin{equation}
\mathcal S_{\alpha\beta}(X)
=\Delta_{\alpha\beta}X+\mathcal R_{\alpha\beta}(X)=\Delta_{\alpha\beta}\bigg{(}\mathcal I+\frac{\mathcal R_{\alpha\beta}}{\Delta_{\alpha\beta}}\bigg{)}X,
\label{B1}
\end{equation}
where $\Delta_{\alpha\beta}=\lambda_\alpha-\lambda_\beta$, $\mathcal R_{\alpha\beta}(X)=N_\alpha X-XN_\beta$ and $\mathcal I(X)=X$ is the identity superoperator. Due to $\Delta_{\alpha\beta}\neq 0$, as long as one proves $\mathcal R_{\alpha\beta}$ is nilpotent, $\mathcal S_{\alpha\beta}^{-1}(X)$ can be obtained. To this aim, we re-express $\mathcal R_{\alpha\beta}$ as follows
\begin{equation}
\mathcal R_{\alpha\beta}=L_{N_\alpha}-R_{N_\beta},
\label{B2}
\end{equation}
where $L_{N_\alpha}(X)\equiv N_\alpha X$ and $R_{N_\beta}(X)\equiv XN_\beta$. The two operations satisfy $[L_{N_\alpha},R_{N_\beta}](X)=L_{N_\alpha}(XN_\beta)-R_{N_\beta}(N_\alpha X)=N_\alpha XN_\beta-N_\alpha XN_\beta=0$. Then, by making use of the binomial formula, we find
\begin{equation}
\begin{aligned}
\mathcal R_{\alpha\beta}^{m}(X)
&=(L_{N_\alpha}-R_{N_\beta})^m(X)\\
&=\sum_{k=0}^{m}\binom{m}{k}(-1)^{m-k}
N_\alpha^k XN_\beta^{m-k},
\end{aligned}
\label{B3}
\end{equation}
where $k<\nu_\alpha$ and $m-k<\nu_\beta$ due to the fact that $N_\alpha^{\nu_\alpha}=N_\beta^{\nu_\beta}=0$. Thus, we have $\mathcal R_{\alpha\beta}^{\nu_\alpha+\nu_\beta-1}=0$ when $m\geqslant\nu_\alpha+\nu_\beta-1$, from which one sees $\mathcal R_{\alpha\beta}$ is nilpotent. We can derive the expression of $\mathcal S_{\alpha\beta}^{-1}$ in terms of a geometric series as follows
\begin{equation}
\begin{split}
\mathcal S_{\alpha\beta}^{-1}(X)
&=\frac{1}{\Delta_{\alpha\beta}}
\bigg{(}\mathcal I+
\frac{\mathcal R_{\alpha\beta}}{\Delta_{\alpha\beta}}\bigg{)}^{-1}(X)\\
&=\sum_{m=0}^{\nu_\alpha+\nu_\beta-2}
\frac{(-1)^m}{\Delta_{\alpha\beta}^{m+1}}
\mathcal R_{\alpha\beta}^{m}(X)\\
&=\sum_{m=0}^{\nu_\alpha+\nu_\beta-2}\sum_{k=0}^{m}
\frac{(-1)^m}{\Delta_{\alpha\beta}^{m+1}}
\binom{m}{k}(-1)^{m-k}N_\alpha^k XN_\beta^{m-k}.
\label{B4}
\end{split}
\end{equation}
Setting $l=m-k$ and using the nilpotency conditions $k<\nu_\alpha$ and $l<\nu_\beta$, we recover Eq.~\eqref{24} from Eq.~\eqref{B4}.
When $N_\alpha=N_\beta=0$, only the term of $k=l=0$ remains, and one easily checks that $\mathcal S_{\alpha\beta}^{-1}(X)=X/\Delta_{\alpha\beta}$.

\section{Example III}\label{app:C}

\begin{figure}[!htbp]
\centering
\includegraphics[width=\linewidth]{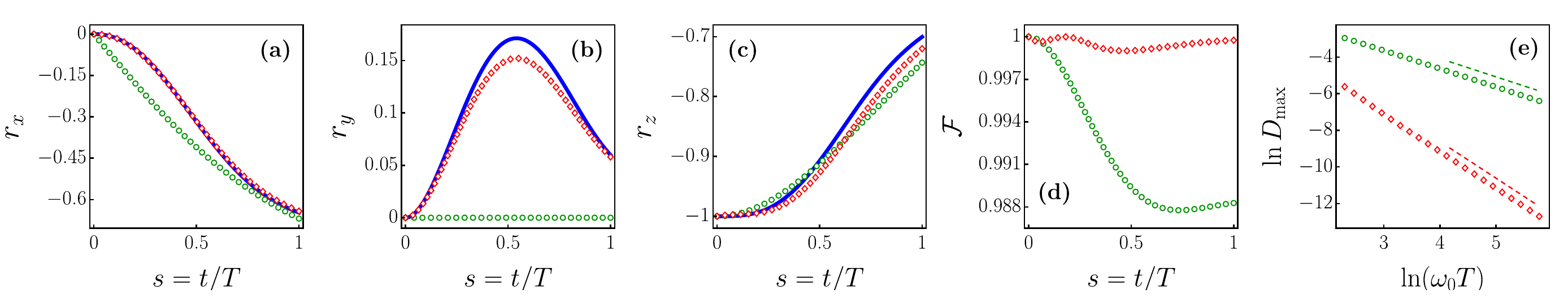}
\caption{The Bloch components (a) $r_x(s)$, (b) $r_y(s)$ and (c) $r_z(s)$ are plotted as functions of $s$. The blue solid curves in (a)-(c) denote the exact numerical solution. (d) Uhlmann fidelity $\mathcal F(s)=\mathcal F[\rho^{[n]}(s),\rho(s)]$ for $n=0,1$ versus $s$. In (a)-(d), we use $\omega_0 T=5$. (e) Maximum trace distance $D_{\max}^{[n]}(T)$ over $0\leqslant s\leqslant1$ versus $\omega_0 T$ in natural-logarithmic coordinates. Green open circles and red open diamonds in (a)-(e) denote the zeroth- and first-order QAPT, respectively. The dashed lines in (e) indicate the $T^{-1}$ and $T^{-2}$ scaling laws. The fitted slopes for the zeroth- and first-order QAPT are $-0.9996$ and $-2.0022$, respectively. Other parameters are chosen as $\Delta(s)=\Delta_f s$, $\Gamma/\omega_0=0.43$ and $\Delta_f/\omega_0=0.9$.}
\label{fig:lz-energy-dephasing}
\end{figure}

In this appendix, we illustrate the effectiveness of the matrix recursion for a degenerate Liouvillian spectrum, displayed in Sec.~\ref{sec:6}, by using the example of the  Landau-Zener Hamiltonian under the influence of dephasing~\cite{Avron2011Dephasing}. The dynamics of this model is described by the following Lindblad master equation as
\begin{equation}
\frac{\mathrm d}{\mathrm dt}\rho(t)
=-\mathrm i[\hat H_{\mathrm{LZ}}(t),\rho(t)]
-\Gamma[\hat P_-(t)\rho(t)\hat P_+(t)+\hat P_+(t)\rho(t)\hat P_-(t)] ,
\label{C1}
\end{equation}
where $\hat{P}_\pm(t)=|\pm(t)\rangle\langle\pm(t)|$ with $|\pm(t)\rangle$ being the instantaneous eigenstates of $\hat{H}_{\mathrm{LZ}}(t)$ and $\Gamma>0$ is the dephasing rate. By introducing the rescaled time $s=t/T$ and setting the driving protocol as $\Delta(s)=\Delta_f s$, the corresponding Liouvillian superoperator reads
\begin{equation}
\mathbb L(s)=
\begin{bmatrix}
0&0&0&0\\
0&-\Gamma\cos^2\theta(s)&-\omega_0&\Gamma\sin\theta(s)\cos\theta(s)\\
0&\omega_0&-\Gamma&-\Delta(s)\\
0&\Gamma\sin\theta(s)\cos\theta(s)&\Delta(s)&-\Gamma\sin^2\theta(s)
\end{bmatrix},
\label{C2}
\end{equation}
where $\theta(s)=\arctan[\Delta(s)/\omega_0]$. The right generalized eigenvectors are
\begin{equation}
\setlength{\arraycolsep}{2pt}
|\mathcal D_0^{(1)}(s)\rangle\rangle =
\begin{bmatrix}1&0&0&0\end{bmatrix}^{\mathrm T},\;
|\mathcal D_0^{(2)}(s)\rangle\rangle =
\begin{bmatrix}0&\sin\theta(s)&0&\cos\theta(s)\end{bmatrix}^{\mathrm T},\;
|\mathcal D_\pm(s)\rangle\rangle =
\frac{1}{\sqrt{2}}\begin{bmatrix}0&\cos\theta(s)&\mp\mathrm i&-\sin\theta(s)\end{bmatrix}^{\mathrm T},
\label{C3}
\end{equation}
and the corresponding left generalized eigenvectors are
\begin{equation}
\langle\langle\mathcal E_0^{(1)}(s)| =
\begin{bmatrix}1&0&0&0\end{bmatrix},\quad
\langle\langle\mathcal E_0^{(2)}(s)| =
\begin{bmatrix}0&\sin\theta(s)&0&\cos\theta(s)\end{bmatrix},\quad
\langle\langle\mathcal E_\pm(s)| =
\frac{1}{\sqrt{2}}\begin{bmatrix}0&\cos\theta(s)&\pm\mathrm i&-\sin\theta(s)\end{bmatrix}.
\label{C4}
\end{equation}
One easily finds that $\mathbb L(s)$ has two degenerate instantaneous eigenvalues $\lambda_0(s)=\lambda_1(s)=0$ with $d_{0}=2$ and two non-degenerate instantaneous eigenvalues $\lambda_\pm(s)=-\Gamma\pm\mathrm i\sqrt{\omega_0^2+\Delta^2(s)}$ with $d_\pm=1$. The matrix is diagonalizable and these distinct eigenvalues remain separated throughout the evolution, so the degenerate QAPT in Sec.~\ref{sec:6} can be applied here with $D_0(s)=[|\mathcal D_0^{(1)}(s)\rangle\rangle,|\mathcal D_0^{(2)}(s)\rangle\rangle]$ and $E_0(s)=D_0^\dagger(s)$.

We assume the initial state is $\rho(0)=|1\rangle\langle1|$, which is represented by $|\rho(0)\rangle\rangle=|\mathcal D_0^{(1)}(0)\rangle\rangle-|\mathcal D_0^{(2)}(0)\rangle\rangle$ in the superoperator formalism. For this chosen initial state, using Eq.~\eqref{19}, we find the zeroth-order adiabatic solution as
\begin{equation}
|\rho^{(0)}(s)\rangle\rangle
=|\mathcal D_0^{(1)}(s)\rangle\rangle-|\mathcal D_0^{(2)}(s)\rangle\rangle ,
\label{C5}
\end{equation}
where $U_0^{(0)}(s,0)=\mathds{1}_2$. Using Eq.~\eqref{50}, the first-order QAPT correction to $|\rho^{(0)}(s)\rangle\rangle$ is given by
\begin{equation}
\begin{aligned}
|\rho^{(1)}(s)\rangle\rangle
={}&\frac{\Delta_f}{2\omega_0\Gamma^3}
\left[
 \frac{\Gamma^2}{2}\sin[2\theta(s)]
 +(\Gamma^2-2\omega_0^2)\theta(s)
 +\frac{2\omega_0^3}{\sqrt{\omega_0^2+\Gamma^2}}
  \arctan\!\left(\frac{\Delta(s)}{\sqrt{\omega_0^2+\Gamma^2}}\right)
 \right]|\mathcal D_0^{(2)}(s)\rangle\rangle\\
&-\frac{1}{\sqrt{2}}\left[
 \frac{\dot\theta(s)}{\lambda_+(s)}
 -U_+^{(0)}(s,0)\frac{\dot\theta(0)}{\lambda_+(0)}
 \right]|\mathcal D_+(s)\rangle\rangle-\frac{1}{\sqrt{2}}\left[
 \frac{\dot\theta(s)}{\lambda_-(s)}
 -U_-^{(0)}(s,0)\frac{\dot\theta(0)}{\lambda_-(0)}
 \right]|\mathcal D_-(s)\rangle\rangle ,
\end{aligned}
\label{C6}
\end{equation}
where $U_\pm^{(0)}(s,0)=\exp[\int_0^s\lambda_\pm(\xi)\,\mathrm d\xi/v]$.

In Fig.~\ref{fig:lz-energy-dephasing}, we compare the Bloch components predicted by the QAPT with the exact numerical simulations. Similar to the non-degenerate case, the adiabatic approximation yields incorrect prediction of $r_y(s)=0$. The first-order QAPT of Eq.~\eqref{C6} corrects this error and obtains analytical results much closer to the exact numerical solution, as demonstrated by the Uhlmann fidelity in Fig.~\ref{fig:lz-energy-dephasing}(d). To examine the dependence of the truncation error on the total evolution time, we use the maximum trace distance defined in Eq.~\eqref{60}. As shown in Fig.~\ref{fig:lz-energy-dephasing}(e), the error decreases with $\omega_0 T$ at both orders, consistent with the error scaling $D_{\max}^{[n]}(T)\propto T^{-(n+1)}$.

\bibliography{reference}

\end{document}